\documentclass[manuscript]{aastex701}

\usepackage{amssymb}
\usepackage{amsmath}
\usepackage{gensymb}
\usepackage{booktabs}
\usepackage{subcaption}
\usepackage{microtype}

\usepackage{array}

\shorttitle{An EMCCD-based Meteor Survey}
\shortauthors{Mazur et al.}
\submitjournal{PASP}

\begin{document}

\title{An EMCCD-based Meteor Survey: Synthetic Modeling, Debiasing, and Current Status}

\author[0000-0002-7662-9046]{M. J. Mazur}
\affiliation{Department of Earth Sciences, Western University, London, Ontario N6A 3K7, Canada}
\email[show]{mmazur5@uwo.ca}
\correspondingauthor{M. J. Mazur}

\author[0000-0001-6130-7039]{P. G. Brown}
\affiliation{Department of Physics and Astronomy, Western University, London, Ontario N6A 3K7, Canada}
\affiliation{Centre for Planetary Science and Exploration, Western University, London, Ontario N6A 5B7, Canada}
\email{pbrown@uwo.ca}

\author[0000-0002-5037-5674]{P. Gural}
\email{pgural@gmail.com}
\affiliation{Gural Software and Analysis LLC, 351 Samantha Dr., Sterling, VA 20164, USA}

\author[0000-0003-4166-8704]{D. Vida}
\email{denis.vida@gmail.com}
\affiliation{Department of Physics and Astronomy, Western University, London, Ontario N6A 3K7, Canada}

\author[0000-0001-6010-1784]{M. Campbell-Brown}
\email{margaret.campbell@uwo.ca}
\affiliation{Department of Physics and Astronomy, Western University, London, Ontario N6A 3K7, Canada}

\begin{abstract}
We describe the design, operation and debiasing of the CAMO EMCCD camera system, four medium-field (14.7\textdegree) cameras operating in two pairs in southern Ontario since 2016 alongside the other Canadian Automated Meteor Observatory (CAMO) optical systems and the Canadian Meteor Orbit Radar (CMOR). At 32.7 frames s$^{-1}$ the cameras reach a stellar limit of +10.5 and a meteor peak-magnitude limit of about +8 (masses near 10$^{-7}$ kg at 30 km s$^{-1}$), a difference of more than 2 magnitudes between the stellar and meteor limits. More than 1.6 million meteors have been recorded and 194,370 two-station orbits computed. We enumerate twelve observational biases and measure the pipeline detection efficiency by injecting synthetic meteors into real imagery: recovery falls from 96\% at peak magnitude +5 to 34\% at +7 and 21\% at +9, and the minimum detectable radiant offset from the camera line of sight (25\textdegree--37\textdegree\ at 11 km s$^{-1}$, 4\textdegree--6\textdegree\ at 72 km s$^{-1}$) is the largest geometric bias. For the 151,355 two-station meteors observed before 2025 which start and end entirely in the field of view we derive a cumulative mass index of $s \approx 1.96$--$2.32$ over $10^{-6}$--$10^{-3}$ kg and a debiased mass-limited velocity distribution proportional to $(v/20\,\mathrm{km\,s^{-1}})^{-4.43 \pm 0.20}$ above 30 km s$^{-1}$, which shows an excess below 20 km s$^{-1}$ relative to earlier radar and optical surveys. The sporadic flux derived from the same sample is consistent with standard interplanetary dust flux models. A June 2025 upgrade to 85 mm f/1.2 lenses has raised the stellar limit to +12 and shifted the detected meteor peak-magnitude distribution about 2 magnitudes fainter.
\end{abstract}


\section{Introduction}
\label{sec:introduction}
Astronomical CCD imaging emerged in the late 1970s and matured through the 1980s and 1990s as detector formats, quantum efficiency, and noise performance steadily improved, making CCDs the dominant visible/near-IR sensor for astronomy. Sensitivity was further improved by coupling an image intensifier to a CCD (an ICCD), but the added optics and phosphor-screen readout of ICCDs increase shot noise and discard spectral information. The electron-multiplying CCD (EMCCD), developed by e2V and Texas Instruments as ICCDs were maturing, avoids these compromises: with no intensifier stage, an EMCCD can be more compact and cheaper than an ICCD while achieving comparable or higher gain, and the lack of intervening optics preserves both quantum efficiency and spectral information.

EMCCDs are so named because they have an electron multiplication (EM) stage in addition to the standard readout. After photons are converted to electrons, they pass through the EM stage containing hundreds of registers and are multiplied through the process of impact ionization. With a traditional CCD, clock-induced charge (CIC) is considered a source of noise. With EMCCDs, however, it is used to achieve EM gains of up to several thousand without a subsequent increase in read noise. The effective read noise for an EMCCD sensor at high gains, for example, can be less than 1 $\mathrm{e}^-$ compared to the 3--10 $\mathrm{e}^-$ that are expected with a modern CMOS or CCD sensor. 

The Canadian Automated Meteor Observatory (CAMO) was built in 2012 as an optical complement to the Canadian Meteor Orbit Radar (CMOR). At the time, its key goals were to record counterparts to CMOR radar meteors and to better understand ablation behaviour through high spatial and temporal resolution observations \citep{Weryk2013}. To achieve this, CAMO consists of 3 camera systems. The first is a mass influx ICCD camera operating at 20 fps, which measures meteors down to a limiting peak magnitude of approximately 6.5. The guided camera system - with its two cameras - first detects a meteor in a wide-field camera and then directs a mirror system to point, track and image the meteor onto a narrow-field ICCD camera. This system has been shown to achieve spatial resolutions of 4 m at frame rates of more than 100 fps with limiting peak magnitudes of about 5.5 \citep{Weryk2013}. The EMCCD cameras discussed in this paper \citep{Gural2022} were added to CAMO to allow for observations of smaller meteoroids than was possible with the other instruments making up CAMO. With this addition, CAMO images meteors to a limiting peak magnitude of about +8 from two stations, some 4 magnitudes below the completeness limit of the wide-field video networks and, to our knowledge, fainter than any other multi-station optical survey producing trajectories and orbits in large numbers. Single-station wide-field systems such as Tomo-e Gozen reach fainter limits still \citep{Ohsawa2019CMOS}, but without the second station they yield neither trajectories nor orbits. 

Historically the debiased velocity and mass distributions of the sporadic meteoroid complex at Earth have relied on two kinds of observational survey. Photographic and wide-field video networks, which have been complete only for meteors brighter than about +4 (masses of order $10^{-5}$ kg and larger at 30 km s$^{-1}$), supplied the classical optical determinations \citep{JacchiaVernianiBriggs1967, Erickson1968} and continue to do so \citep{Jenniskens2016Established, Vida2021-GMN}. Complementing these are meteor radar measurements which reach $10^{-7}$ kg and below but carry biases of their own (the initial trail radius, Faraday rotation and the echo-height ceiling) whose correction is model dependent \citep{Ceplecha1998-1,Taylor1995, Moorhead2017}. The most complete recent optical flux estimate in the intervening mass range is that of \citet{Koschny2017Doublestation}, who debiased some 20,000 double-station intensified-video meteors from CILBO and recovered the \citet{Grun1985} flux over $10^{-6}$--$10^{-3}$ kg, but only for one choice of luminous efficiency; the alternatives shift their mass scale by 1--1.5 orders of magnitude, and their sample is complete only above $\approx 10^{-3}$ kg. Below that, at peak magnitudes of +6 to +8, no multi-station optical survey has yet produced a debiased speed or mass distribution. The combined interplanetary flux model of \citet{Drolshagen2017Accumulation} bridges the $10^{-7}$--$10^{-3}$ kg range by interpolation between the Gr\"un model and the fireball data rather than by measurement. A second difficulty is specific to faint-meteor imaging. The stellar limiting magnitude of a camera, which is what the hardware specification predicts, does not fix its limiting magnitude for a moving source (a meteor dwells on each pixel for a small fraction of a frame and is recorded only if the detection software links three or more such frames). Here we show in Section~\ref{subsec:limitingmag} that the two differ by more than 2 magnitudes for the present system. Neither the completeness of a faint optical survey nor the corrections needed to debias it can therefore be inferred from the instrument alone; they have to be measured as an end-to-end exercise from photon through the detection piepline.

This paper describes the raw meteor population recorded by the cameras and the corrections needed to infer the true meteoroid population impacting Earth. In Section~\ref{sec:system} we describe the cameras, their siting and pointing, the detection and trajectory pipeline, and the astrometric and photometric calibration, including the system limiting magnitude and the associated detectable meteor peak-magnitude. Section~\ref{sec:biases} enumerates the twelve observational biases we have considered and indicates for each whether the correction was applied, bounded, or ignored as being insignificant. Section~\ref{sec:synthetic} develops the synthetic injection-and-recovery framework by which detection efficiency is measured directly. Section~\ref{sec:results} presents the raw speed, begin-height and cumulative mass distributions of the pre-2025 EMCCD meteor sample, which serve to validate the measurements against the known showers, and then the two debiased results: the mass-normalized velocity distribution and the sporadic meteoroid flux. Sections~\ref{sec:discussion} and \ref{sec:conclusions} compare these against previous optical and radar measurements.

\section{The EMCCD System}
\label{sec:system}
Here we describe the hardware, the acquisition and detection software, the observing configuration, and the reduction pipeline for our EMCCD meteor survey. Each was arrived at through empirical testing over several years of operation, and the pointings, the binning, and the choice of EM gain are each the outcome of optimizations chosen to focus on different aspects of the faint meteor population. 

\subsection{Cameras and sites}
\label{subsec:cameras}
The camera system described here consists of four medium-field-of-view cameras set up at the two main sites operated by the Western Meteor Physics Group (WMPG) in Southern Ontario, Canada. The N\"{u}v\"{u} HN\"{u}1024 cameras are based on the Teledyne e2v CCD201-20 back-illuminated, frame-transfer sensor with 1024x1024 13$\mu$m pixels. Running at a readout rate of 20\,$\mathrm{MHz}$ and a clock rate of 10\,$\mu\mathrm{s}$, the readout noise is \textless 0.1\={e} at EM gains up to 1000. This allows for a full-frame capture rate of 16.7 frames per second (fps). However, in normal operation, the frames are $2\times2$ binned to achieve a frame rate of 32.7 fps. This helps limit trailing losses giving more points along the meteor tracks and more accurate astrometric reductions. 

The manufacturer lists dark current as 0.0004 $\mathrm{e}^-$/pixel/s at -85\textdegree\ C, increasing with temperature and EM gain. In practice, the effective dark current can be more than three orders of magnitude higher. Regardless, dark current is not a major source of noise with the high frame rates that are used in our survey.

\begin{table}
    \caption{Site and Camera Details}
    \centering
    \begin{tabular}{l p{0.31\linewidth} p{0.31\linewidth}}
    \hline
    & 50-mm configuration & 85-mm configuration \\[-6pt]
    & (2016 -- June 2025) & (July 2025 -- present) \\
    \hline
    Location 1 (Lat., Long.) & 43.264$^\circ$N, 80.772$^\circ$W & --\\
    Location 2 (Lat., Long.) & 43.194$^\circ$N, 81.316$^\circ$W & --\\
    Pointing 1F/2F ($\theta , \phi$) & 25.1$^\circ$,127.2$^\circ$ / 24.2$^\circ$,83.4$^\circ$ & --\\
    Pointing 1G/2G ($\theta , \phi$) & 43.0$^\circ$,120.3$^\circ$ / 42.8$^\circ$,90.3$^\circ$ & --\\
    Camera & N\"{u}v\"{u} HN\"{u}1024 & --\\
    Sensor & Teledyne e2v CCD201-20 & --\\
    Pixels & $1024\times1024$ 13\,$\mu\mathrm{m}$ & --\\
    Digitization & 16-bit & --\\
    Readout Noise & $<$0.1 $\mathrm{e}^-$ & --\\
    Dark Current @ -85$^\circ$C & 0.0004 $\mathrm{e}^-$/pixel/s & --\\
    EM Gain & 100--200 & 200\\
    Quantum Efficiency (QE) & ca. 95$\%$ & --\\
    Framerate ($1\times1$/$2\times2$) & 16.7/32.7 fps & 32.7 fps\\
    Lens & Nikkor 50-mm f/1.2 & Rokinon 85-mm f/1.2\\
    Field-of-View & $14.7^{\circ}$ $\times$ $14.7^{\circ}$ & $9.0^{\circ}$ $\times$ $9.0^{\circ}$\\
    Plate Scale ($1\times1$/$2\times2$) & $53.6^{\prime\prime}$/$107.3^{\prime\prime}$ per pixel (nominal);\newline $103.4^{\prime\prime}$ measured ($2\times2$) & $63.1^{\prime\prime}$ per pixel\\
    Resolution at 100 km ($1\times1$/$2\times2$) & 25/50 m & 29 m\\
    Stellar Magnitude Limit & 10.5 & 12.0\\
    \hline
    \end{tabular}
    \label{tab:EMCCDspecs}
\end{table}

\begin{figure}
    \centering
    \includegraphics[width=\textwidth]{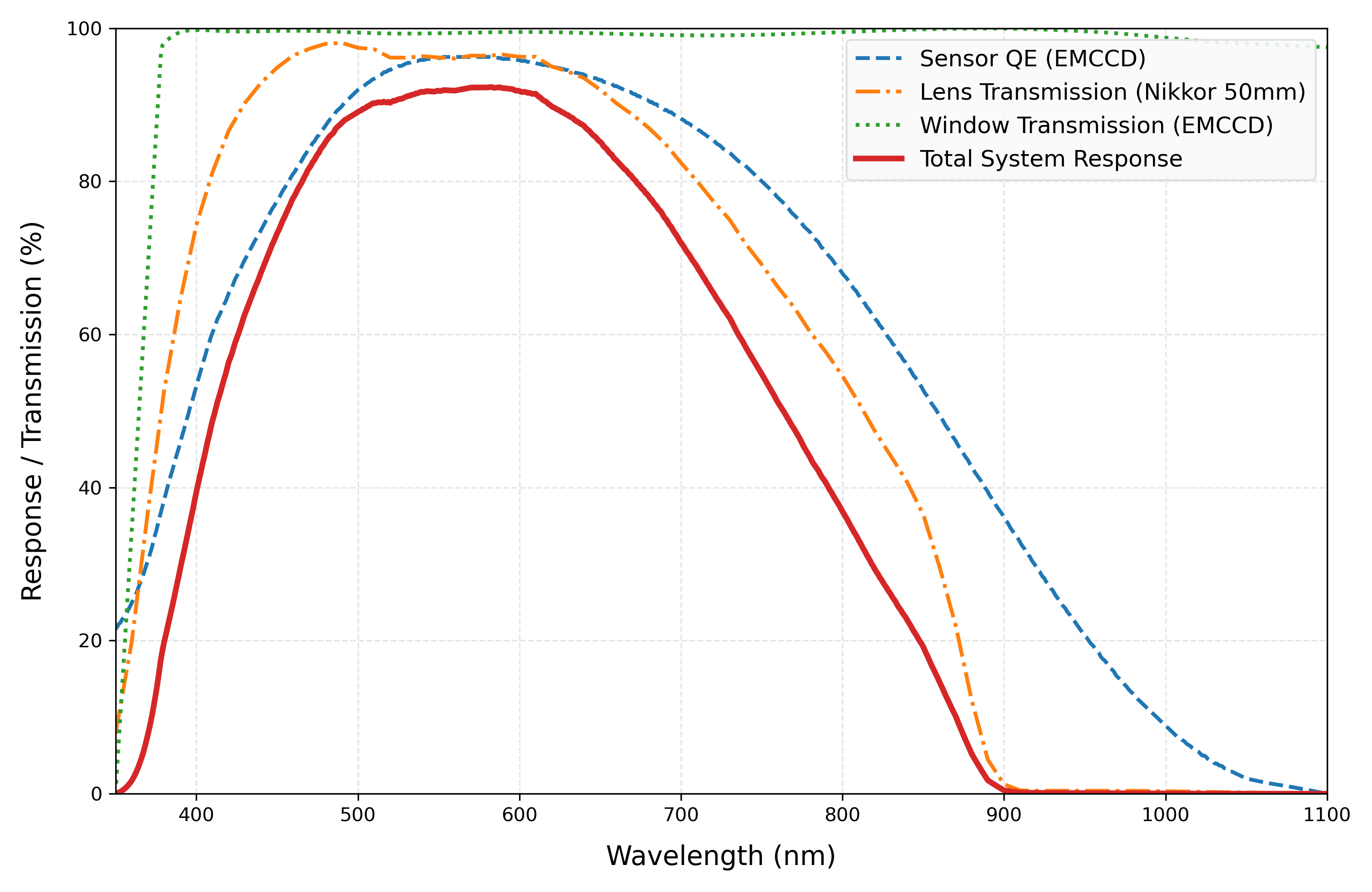}
    \caption{The effective optical response of the EMCCD system depends on the QE of the sensor as well as the transmission through the camera window and lens. Sensor QE - digitized from https://www.nuvucameras.com/products/hnu-1024, Lens transmission - \citet{Nagasawa2016}.}
    \label{fig:EffectiveQE}
\end{figure}

The e2v sensors in our cameras are back-illuminated, giving them a QE and spectral response that is enhanced when compared to front-illuminated sensors. Figure \ref{fig:EffectiveQE} shows that the spectral response of the sensor extends from less than 250 nm to 1100 nm and that the maximum QE is close to 95\% at a wavelength of about 550 nm. However, when the absolute throughput of the Nikkor lens \citep{Nagasawa2016} and camera window are convolved with the sensor QE, the usable wavelength range is reduced to 350 nm to 900 nm.

Several fast, prime lenses (Fujinon 50 mm f0.95, Fujinon 75 mm f0.95, Canon 50 mm f0.95, and Nikkor 50 mm f1.2) were tested during the first year of operation before deciding on Nikkor 50 mm f1.2 lenses, which were chosen due to their good corner-to-corner optical performance. The effective field-of-view, using these lenses, is 14.7\textdegree\ on each side with a plate scale of 103.4"/pixel with $2\times2$ binned.

Two of the four cameras are located at the Elginfield Observatory about 25 km north of London, Ontario. The other two cameras are situated at the site of the Canadian Meteor Orbit Radar (CMOR) approximately 40 km to the east of the Elginfield Observatory near Tavistock, Ontario.

Since both camera sites are surrounded by farmland, the environment can be dusty in the summer months, and the cameras are housed in sealed, temperature-controlled aluminum enclosures on pan-tilt mounts inside automated roll-off roof sheds housing several other meteor camera systems. A suite of sensors monitor transparency, sky brightness, humidity, wind, and temperature and, when conditions are considered safe for operation, the CAMO shed roof opens automatically and data collection begins as described in detail elsewhere \citep{Weryk2013, Vida2021-camo}.

At both sites, the visible sky extends from about 30 degrees above the horizon to the zenith, and obstructions to the field-of-view at the Elginfield site prevent us from looking towards the south, which limits us to north-facing camera pointings. The cameras are aligned to create two overlapping sample volumes between the sites. One pair is pointed with an elevation angle of approximately 70 degrees, while the other is set to look much lower, with an elevation angle of about 40 degrees. By choosing two different angles, we can tune the camera pairs to be most effective for different height and distance ranges. The lower pointing camera pair, for example, is most effective for sampling the entire range of meteor heights from about 70 km to 120 km height while the second, higher-pointing pair is only effective at capturing meteors with heights greater than 90 km. The ideal pointings have been chosen to have a minimum overlap area of 200$\,\mathrm{km^2}$ over heights of 100 km to \textgreater120 km (high-pointing cameras) and 70 km to \textgreater120 km (low-pointing cameras).

While this is the configuration for most of the survey interval, during the first year of operation the camera pairs observed nearly adjacent patches of sky at low zenith angles. The cameras were set to full resolution (no binning) and an EM gain of 100, with two optimum heights of 90 km and 110 km chosen to sample low (10--20 km s$^{-1}$) and high (50--70 km s$^{-1}$) velocities. Two problems emerged: meteors passing through the fields-of-view of more than two cameras broke the reduction pipeline, and the 16.7$\,\mathrm{fps}$ frame rate was found to be marginal for capturing short-lived or fast meteors. The lower frame rate also resulted in noticeably degraded trajectory solution accuracy, particularly speeds.  Both were addressed in March 2018 by adopting $2\times2$ binning and the new pointings given above. Binning doubles the frame rate to 32.7$\,\mathrm{fps}$, which solves the undersampling of fast meteors to some extent, but it also doubles the astrometric plate scale. This trade produces a gain in SNR, an increase in the number of meteor track points, and reduced trailing losses which was found to greatly outweigh the small reduction in astrometric precision in terms of final trajectory accuracy.

While EM gains of up to 5000 are possible, we have found, however, that the practical limit for medium-field, unattended imaging is between 200 and 500. Tests at different EM gains show that, although there are only minimal changes in limiting magnitude, the SNR of the detected objects increases. Ultimately, due to the risk of permanent sensor damage or sensor degradation due to planes and bright stars passing through the field, we have settled on a compromise gain of 200. The resultant 2x2 binned images routinely show stars fainter than 10$^{\mathrm{th}}$ magnitude and meteors with peak magnitudes down to about 8 with individual track segment detections fainter than magnitude 8 using only 30-ms exposures.

\subsection{Detection and trajectory pipeline}
\label{subsec:pipeline}
 The design is built around automated operations - while the system is running, imagery is streamed to disk and saved in 10-minute video containers. Originally developed for earlier all-sky video systems, the file format consists of sequential 16-bit integer images with the first 116 bytes of each frame containing header data. Saving in this format is lossless and ensures cross-compatibility with other WMPG data reduction and visualization tools.

The next stage in the pipeline processes the data through the DetectionApplication (DetApp) software described by \citet{Gural2022}. The imagery is processed in contiguous blocks of 64 frames, using the Camera for All-Sky Meteor Surveillance (CAMS) maximum temporal pixel compression algorithm \citep{Jenniskens2011}. This forms temporal statistical moments for the mean and standard deviation of an image stack, as well as the temporal maximum value and its associated frame number per pixel. The maximum value pixels of a specific frame provide a $1.5\sigma$ threshold exceedance list of pixels that crossed above the background for that frame. The pixel exceedance list is passed through a fast cluster (blob) detector, the clusters are centroided and then an integrated SNR is computed. If the SNR exceeds a user-defined threshold, the centroid positions are fed to a multi-frame, multi-track Kalman filter module \citep{Blair1993,Gural2016}. This tracker aggregates linearly propagating meteor traces and is integrated into the software processing flow to effectively span continuously across the 64 frame processing blocks. The process is repeated for $2\times$ and $4\times$ decimated images to ensure that, for the $103.4^{\prime\prime}$ angular resolution of the system, any long streaks with high apparent angular velocity in a frame are made short enough to be effectively detected by the clustering algorithm's limited association diameter (spatial hierarchical processing using a custom design which extracts the mean of the N highest N$\times$N pixels for N$\times$ decimation). The alternative would be to employ a line or streak detector at a much higher computation cost. The detection algorithm thus effectively processes imagery at the collected $32\,\mathrm{Hz}$ frame rate of the system, but is currently deployed as a post-collection process executed the following morning.

When a meteor track is detected, there is a post-processing step of leading-edge positional refinement of the meteor trace on a multi-frame basis. This is performed by a matched filter (template matching) that hypothesizes variations on the starting position and apparent angular velocity across the focal plane. The variational fine tuning is performed by a particle swarm optimizer that maximizes the maximum likelihood estimate for the propagating streak \citep{Gural2022}. Most meteors observed by the EMCCD system were found to obey a constant angular velocity across the focal plane. However, a few encountered geometric conditions that required adding a pseudo-acceleration term to the motion hypothesis (pseudo-acceleration, since the angular velocity change could arise from geometry and/or actual deceleration of the meteor). The revised meteor track's leading edge positions per frame are then reported to the multi-site aggregation and trajectory estimation process.

After detection is complete, the events from the two sites are correlated to find coincident events that are then sent to the trajectory solver. For quick look analysis and state of health the code that we use, named evcorr, first performs a simple time-based correlation and can then compute trajectories by several different methods. MILIG \citep{Borovicka1990}, SMETS \citep[based on][]{Borovicka1990}, and Gural \citep{Gural2012} solvers are all available; however, the Gural solver is our default for automated quality-control solutions. 

Although DetApp is able to compute initial trajectory solutions for two-station events during the daylight hours following data collection, we find that they are not of sufficient quality for research purposes. As a result, a separate trajectory solution workflow has been implemented \citep{Vida2020-MC1} which is more complete as it includes numerical uncertainties/errors and updates plates and photometry on each event. All trajectories and orbits reported in Section~\ref{sec:results} come from this second workflow.

\subsection{Astrometric and photometric calibration}
\label{subsec:calibration}
At the end of the night, automatic data processing begins with the DetectionApp program. The results from DetectionApp for all cameras are then passed off to additional packages which correlate the events across cameras, compute orbital elements, and produce text and HTML files for review. For the higher-quality events, and as a check on the quality of the automatic solutions, manual reduction can also be done using either our METAL (METeor AnaLysis) software \citep{WerykBrown2012} or SkyFit2 meteor image analysis software \citep{Vida2021-GMN}.

Flat-field (which corrects for non-uniformities across the image) and dark images (bias offsets in intensity for the entire image) are created by median combining a series of either shutter-closed images for the darks and either night-sky or screen images for the flats. These images are fairly stable with time so are not regularly updated in the automatic workflow. Although the dark current of the sensor is extremely low, it is amplified by the EM stage so must be considered at different EM gains. Instead of collecting separate bias and dark images, we collect a series of shutter-closed images for our standard 30 ms exposure time. These images (which contain both bias and dark signals) are then median combined to create a master bias/dark. For flat-field images, we initially used night-sky flats created by median combining a series of images automatically created by the system every 10 minutes during operation. Although this can give a large number of images to work with, stellar artefacts persist. To avoid this, we have tried screen flats, using a thin 3-D printed diffuser cap. The translucent nature of the screen effectively diffuses ambient daylight and allows for artifact-free flat field images to be acquired. The result of applying these corrections to a raw image is shown in the Supplementary Materials. 

Astrometric plate solutions for the EMCCD cameras are generated using two methods. The first is by manual reduction using METAL to produce master plates for each camera. Over periods of a few nights to weeks, however, pointing drift is large enough to require the installation of new plate solutions. In order to avoid the requirement for manual plate updates, a second method for automatic plate updates has been implemented. This method, known as plauto, compares the master plate created with METAL to automatic solutions generated using the first frame of each 10-minute video file collected during the night. Stars are automatically detected and then each frame is divided into five subareas. The number of stars in each subarea is counted and, if the number exceeds a threshold, the measured positions are compared to the expected positions and used to update the existing astrometric plate solution.

A third manual solution technique uses the SkyFit2 tool from the OpenSource RMS toolkit\footnote{https://github.com/CroatianMeteorNetwork/RMS}. With SkyFit2, star positions are manually picked across the image to build a plate solution. The astrometric fit for the 02G camera from 24 November 2025 gives an RMS residual of 0.1 pixel, which is about $6^{\prime\prime}$ for the EMCCD in this configuration (Supplementary Material SM1).

Although the QE of the EMCCD sensor is very similar to the Gaia G-filter passband, the effective system passband is narrower due to the optics between the sensor and the sky. The EMCCD camera window is a broadband filter with near 100$\%$ transmission from about 350 nm to well above 1.1 um. As a result, it has very little effect on the spectral sensitivity of the system. The 50 mm Nikkor lens, on the other hand, has very little transmission in the IR. This 7-element lens has a passband that ranges from about 350 nm to 900 nm and doesn't cover the reddest part of the Gaia G-band filter. After convolution of the optical component throughputs with the sensor QE, the effective system QE becomes even less sensitive to wavelengths towards the red end of the spectrum. The instrumental photometric response is found to be linear, and the fall-off in light radially from the sensor centre is minimal (See Supplementary Materials).

\subsection{Limiting magnitude and the peak-magnitude deficit}
\label{subsec:limitingmag}
Understanding the limiting magnitude of the system allows us to broadly compare the performance of the EMCCDs with our more traditional Intensified CCD (ICCD) and CCD/CMOS-based cameras. The limiting magnitude of CCD imagery is defined by \citet{Harris1990} as the magnitude at which only 50\% of objects of that magnitude are detected. To do this, \citet{Harris1990} injects synthetic stellar sources of varying magnitudes into real images and then counts the number found by the IRAF package DAOphot. We take a slightly different approach and, instead of synthetic stars, compare our images to known sources from the Gaia DR-2 catalogue \citep{GaiaDR2}.

\begin{figure}
    \centering
    \includegraphics[width=\textwidth]{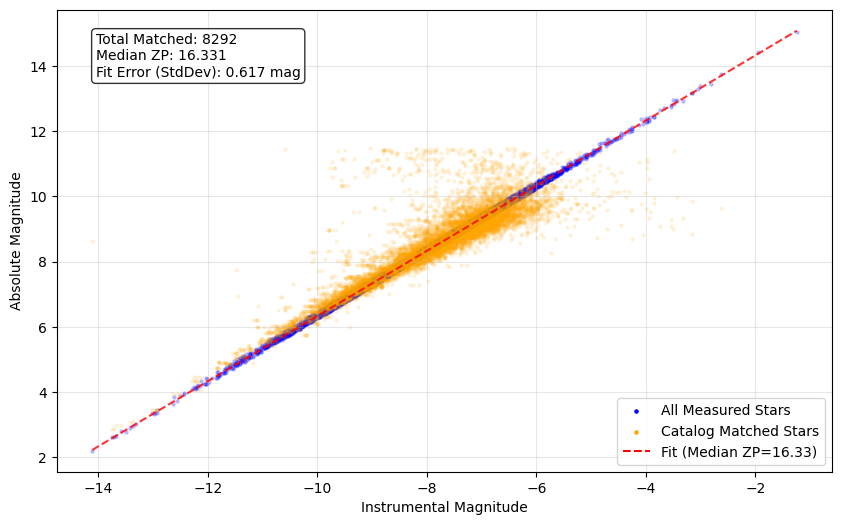}
    \caption{Instrumental magnitudes (EM gain of 200) are plotted against Gaia g-band magnitudes to give instrumental offset and limiting magnitudes for the 02F EMCCD camera for the night of April 29, 2024. Here, there is a strong drop-off in real stellar detections at a magnitude of about 10.5. The orange dots are Gaia DR-2 stars with their g-band magnitudes and the blue dots are measured stars with absolute magnitudes from the calculated zero point.}
    \label{fig:IMagGMag}
\end{figure}

After collecting a series of FITS images at different EM gain settings, we correct for bias and flat field. Stars in the imagery are detected and extracted using algorithms from the RMS toolset\footnote{https://croatianmeteornetwork.github.io/RMS/}, after which we create an astrometric solution. Photometric analysis is done by correlating the detected stars with stars in the Gaia catalogue. Plotting the extracted instrumental magnitudes against the correlated Gaia G-band magnitudes provides a visual representation of both the limiting magnitude and instrumental offset. From Figure \ref{fig:IMagGMag} we interpret the limiting magnitude as the point at which correlation starts to break down and we see more horizontal scatter in the instrumental magnitudes for a given Gaia magnitude. In Figure \ref{fig:IMagGMag} this occurs at about magnitude 10.5. The instrumental offset is the y intercept of the best-fit line drawn through the plotted data. Figure \ref{fig:IMagGMag} shows a derivation of instrumental offset (ZP = 16.3) using the Random Sample Consensus (RANSAC) method of linear estimation.

Although we see stars down to fainter than magnitude 10, we've found that our meteor peak magnitude limit is closer to 8. The faintest individual segments that we detect, however, are consistently around magnitude 10. This means that, although we have a peak magnitude loss of 2+ magnitudes, we are detecting moving objects down to our stellar magnitude limit. Note that this deficit is the central calibration problem of the survey: the empirical loss of more than 2 magnitudes at the peak, against essentially no loss at the level of individual segments is the reason the synthetic modelling of Section~\ref{sec:synthetic} is necessary rather than optional to understand our biases.

\section{Observational Biases}
\label{sec:biases}
As is the case with all meteor observation systems, uncertainties and biases can have a strong effect on the quality and eventual interpretation of the observed data. We consider a wide range of influencing factors in this work, including biases within our data reduction workflow, instrument-related biases, and those that are site-specific. Table \ref{tab:BiasSummary} summarizes the biases considered, whether each is applied in this work to produce our best estimate final debsiased population and where the full derivation can be found. The subsections below give the physical basis and result for each. Known, corrected biases are modeled and applied to the observed data through convolution with bias correction volumes (spatially resolved correction factors), which were created by subdividing the camera overlap volume into cells 100 m on a side.

\begin{table}
    \centering
    \caption{Summary of biases considered in this work.}
    \label{tab:BiasSummary}
    \begin{tabular}{l l l}
    \toprule
    Bias & Corrected? & Derivation \\
    \midrule
    Software detection cutoffs & Applied (empirical cutoffs) & Appendix~\ref{app:biasderivations} \\
    Location (light pollution) & Mitigated (elevation limit) & \S\ref{subsec:cameras} \\
    Flat field non-uniformity & Applied (sensor-level only) & \S\ref{subsec:instrumentalbiases} \\
    In-frame temporal length & Characterized via synthetic data & \S\ref{subsec:instrumentalbiases}, \S\ref{sec:synthetic} \\
    Spectral response & Not corrected & \S\ref{subsec:uncorrected} \\
    Overlap area (collecting volume) & Applied & Appendix~\ref{app:biasderivations} \\
    Range normalization & Applied & \S\ref{subsec:geometricbiases} \\
    Atmospheric extinction & Not corrected (below threshold) & \S\ref{subsec:uncorrected} \\
    Trail length / dwell time & Characterized (informs cutoffs) & Appendix~\ref{app:biasderivations} \\
    Radiant position & Characterized via synthetic data & \S\ref{subsec:geometricbiases}, Appendix~\ref{app:biasderivations} \\
    Time of day & Not corrected (future work) & \S\ref{subsec:uncorrected} \\
    Lunar phase & Not corrected (mitigated operationally) & \S\ref{subsec:uncorrected} \\
    \bottomrule
    \end{tabular}
\end{table}

\subsection{Software and instrumental biases}
\label{subsec:instrumentalbiases}
The data reduction pipeline for the EMCCD camera system relies on custom code based on a blob-detection filter algorithm. Although the method has proven to be effective at detecting faint meteors, there are known limitations that could bias detection efficiency, including a bias against long meteors in cluster/blob detection, a front-end threshold that feeds cluster detection, a bias against short/faint meteors detected in only 2--3 frames, and potential biases in event correlation.

The minimum and maximum rates-of-motion used to filter detections must also be chosen carefully: too restrictive a minimum rejects meteors close to the line of sight, while too permissive a minimum sharply increases processing time and false detections. The equivalent trade-off applies to the maximum cutoff, where fast, potentially hyperbolic meteors are lost if set too low. Based on the expected angular motion of objects imaged by the EMCCD system (Appendix~\ref{app:biasderivations}), we adopt an operational minimum rate-of-motion cutoff of 2.0 pixels/frame and an effectively open upper limit of 150 pixels/frame; the former is slightly more conservative than the theoretical minimum in order to suppress false detections, while the latter permits the detection of meteoroids on hyperbolic orbits. Table~\ref{tab:ObjectMotions} shows that the 2.0 pixel/frame cutoff excludes slow meteors (11 km s$^{-1}$) within about 15\textdegree\ of their radiant at ranges beyond 100 km, which move at only 1.3--1.8 pixels/frame; this loss is part of the radiant-exclusion bias characterized in Section~\ref{subsec:geometricbiases} rather than a separate correction. Software detection efficiency is characterized directly through the synthetic meteor injection and recovery pipeline tests described in Section~\ref{sec:synthetic}.

With the readout in EM mode, significant non-uniformity is seen across all of our sensors, likely due to either a manufacturing artefact (e.g. during the back-thinning process) or an amplifier signal. Flat-field correction is applied at the sensor level, but the effect of the residual, position-dependent sensitivity variation on limiting magnitude is small enough to ignore for both photometric and counting purposes, so we do not project this bias forward onto individual meteor detections.

Meteors visible for fewer than 3 video frames ($<0.1$~s) are not detected by the pipeline; above this threshold, detection likelihood increases but only approaches 100\% for slow, relatively bright meteors visible over many frames. Fast meteors and those with steep entry angles are luminous for less time and are therefore more likely to fall below this threshold, a bias whose magnitude is quantified directly through the synthetic meteor modelling in Section~\ref{sec:synthetic}.

\subsection{Geometric biases}
\label{subsec:geometricbiases}
Geometric biases arise from the location of a meteor relative to the geographic position and pointing of the camera and the orientation of the Earth, and include the observational overlap area between paired cameras, meteor range and zenith angle, apparent angular velocity, radiant position, and time of day. Full derivations for each are given in Appendix~\ref{app:biasderivations}; we summarize the physical basis and results here. Of the effects treated in this subsection, the overlap area and the range normalization are applied as corrections, while the trail length and the radiant position are characterized and fed forward into the synthetic modelling of Section~\ref{sec:synthetic}.

\begin{figure}
    \centering
    \includegraphics[width=\textwidth]{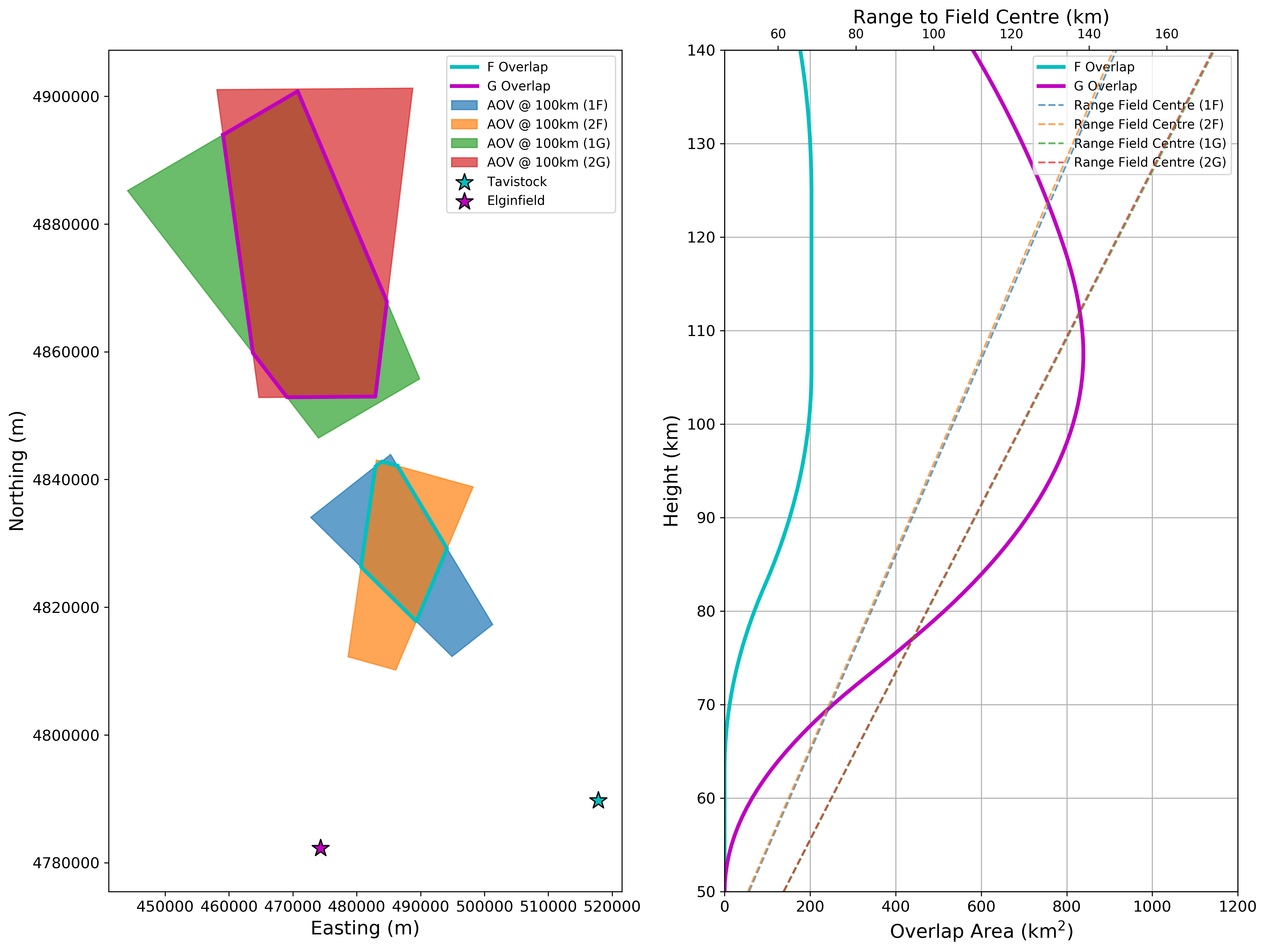}
    \caption{Field areas and their overlaps at 100 km height projected onto the ground are shown on the left. The right shows overlap areas and ranges as a function of height.}
    \label{fig:Overlap100}
\end{figure}

For two-station observations, cameras are oriented so their lines of sight cross between 80 and 110 km height, equidistant from each station. The effective collecting volume for each camera is approximated as a square frustum (Appendix~\ref{app:biasderivations}), and the collecting-area correction at any height is found from the ratio of the common collecting area (CCA) at that height to the CCA at a reference height of 100 km. Figure \ref{fig:Overlap100} shows the individual camera field areas and their overlap at 100 km height.

As the apparent magnitude of a meteor is range dependent, a bias correction considering this should be taken into account. Generally speaking, a meteor that is closer to an observer will appear to be brighter than it would if it were more distant. To compare the brightness of meteors in absolute terms, we assume isotropic emission and neglect path-length effects to transform the observed flux to a standard range of 100 km with a 1/range\textsuperscript{2} proportionality. For a given set of cameras, the slowest meteors will have the lowest begin heights and so tend to be closer to the camera than faster meteors, which have higher begin heights. The limiting absolute magnitude is therefore fainter for slower meteors than for faster meteors -- a selection bias that ultimately affects detection completeness.

The apparent angular velocity of a meteor strongly affects its observability. A meteor moving quickly across the sensor dwells on any given pixel for less time, reducing SNR and making fast meteors harder to detect than slow meteors of equal intrinsic brightness. We derive the trail length in pixels per frame as a function of speed, range, and the meteor's track angle relative to the camera look direction and sensor rows/columns (Appendix~\ref{app:biasderivations}). For the orthogonal-track case, all meteors with realistic speeds and ranges exceed our 2-pixel-per-frame detection threshold; as the track angle approaches the camera line-of-sight, however, slow-moving meteors can fall below threshold, while high-speed meteors remain detectable to within a few degrees of the line-of-sight (Appendix~\ref{app:biasderivations}). Because the point-spread function has a FWHM of about 3 pixels (Appendix~\ref{app:biasderivations}), flux is shared between leading and trailing pixels as a meteor moves, so the actual trail length measured is somewhat larger than the idealized single-pixel case predicts.

\begin{figure}
    \centering
    \includegraphics[width=\textwidth]{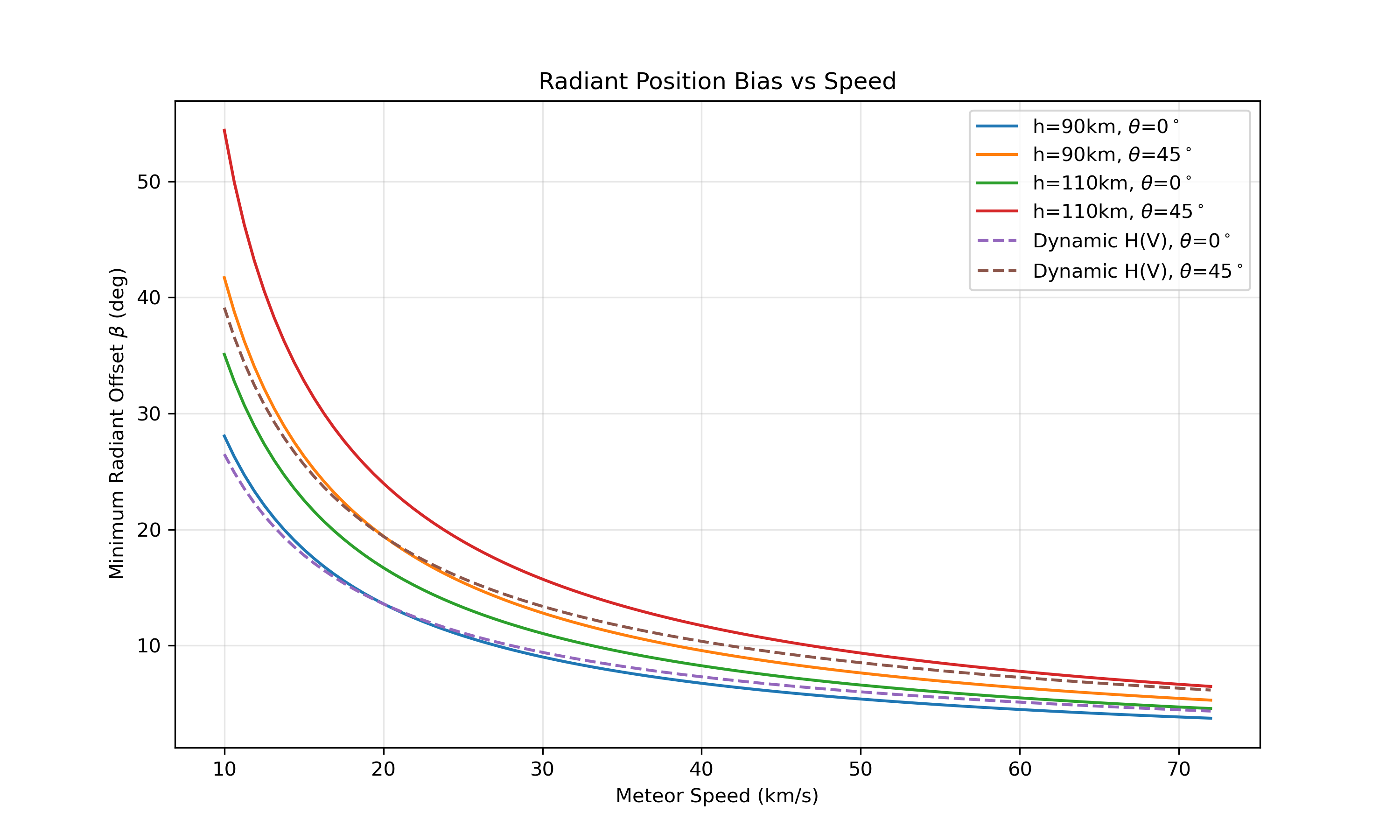}
    \caption{A plot of the minimum radiant offset angle required to detect meteors at different speeds, heights, and zenith angles illustrates the bias towards the detection of high-speed meteors. }
    \label{fig:RadiantOffsetVsSpeed}
\end{figure}

Similar to the trail-length bias, detectability depends on angular velocity, which falls as a meteor's radiant approaches the camera line-of-sight. We derive the minimum radiant offset required for detection as a function of meteor speed, height, and pointing (Appendix~\ref{app:biasderivations}; Figure \ref{fig:RadiantOffsetVsSpeed}); for an 11.2~km/s meteor at 90~km height this offset is 25\textdegree--37\textdegree, while for a 72~km/s meteor at 110~km it is only 4\textdegree--6\textdegree, corresponding to 9--20\% and 0.2--0.6\% of the visible hemisphere, respectively. This is the most significant geometric bias.

\subsection{Biases characterized but not corrected}
\label{subsec:uncorrected}
Four of the twelve effects in Table \ref{tab:BiasSummary} have limits placed on their size but not corrected. The reason they are omitted (or considered negligible) are explained in each case.

\textbf{Spectral response.} Generally speaking, the spectrum of a meteor can be described by a series of emission features superimposed on a black-body or Planck continuum \citep{Borovicka2005}. The emission features describe both the composition of the meteoroid and the atmosphere through which it is passing. This composite spectrum extends from the UV to IR - well beyond the 400-900 nm wavelength range of our system (Figure \ref{fig:EffectiveQE}). The intensities of the emitted atmospheric lines (O, N, N2) are dependent on meteor speed, and since these lines fall towards the red end of the spectrum, faster meteors may not be properly sampled by our red-limited system. The atmospheric oxygen line at 777 nm, for example, occurs where the QE of the system is only 49\% of the peak QE at 580 nm, yet its intensity increases strongly with meteor velocity and can become one of the dominant spectral features in fast meteors \citep{Vojacek2022}. Meteor composition compounds this effect: an Na-enhanced meteor, with its strong sodium line at 589 nm, falls within the system's peak response and should be easier to detect than an iron meteor with most of its luminous energy between about 375 and 550 nm (Appendix~\ref{app:biasderivations}). This bias affects both the size and speed distributions of detected meteors and should be corrected for when comparing to other systems. Without knowledge of the spectra of the observed meteors, however, the correction is difficult to apply and is not considered further here. We hope to apply it in future using data from our spectral meteor tracking system described in \citet{Mazur2024}.

\textbf{Atmospheric extinction.} Related to range normalization, atmospheric extinction increases with both range (via airmass) and decreasing wavelength, primarily through Rayleigh scattering and aerosol optical depth. Using local aerosol \citep{Sioris2017} and ozone \citep{Hosseinian2000} parameters, we model the wavelength-dependent transmission at both sites (Appendix~\ref{app:biasderivations}). A blue-sensitive system loses more signal with increasing zenith angle than a red-sensitive one, so bluer meteors (e.g. low-speed irons) are more affected by extinction than redder, high-speed meteors. Within a single frame, however, the 14.7\textdegree\ north-south field-of-view produces an airmass difference of about 0.3 from top to bottom of the chip, amounting to only 0.06 magnitudes of intra-field extinction at our site's average extinction rate. That is below our photometric uncertainty threshold, so we do not correct for it.

\textbf{Time of day.} If a system consistently observes during a limited time interval, certain radiant regions will be underrepresented, biasing the recovered radiant and (via the apex effect) velocity distribution. Using camera shed open/close logs since 2009, binned into 15-minute intervals, the majority of observing time occurs after local midnight; because the post-midnight sky preferentially samples radiants near Earth's apex, this introduces a bias toward higher-speed meteor detections, and the observed meteor counts do indeed increase after midnight as expected, since faster meteors are produced by smaller meteoroids and are hence more numerous. A full correction requires modelling radiant-dependent detection efficiency as a function of local time -- for example, by building speed-frequency distributions from complete dusk-to-dawn nights and using them to normalize incomplete nights -- which we leave for future work.

\textbf{Lunar phase.} Increased sky background near full Moon lowers SNR and brightens the limiting magnitude; our analytic model predicts more than 5~mag/arcsec$^2$ of added sky brightness between new and full Moon, sufficient to raise the limiting stellar magnitude from about 10th to 8th (Appendix~\ref{app:biasderivations}). In practice this bias is substantially mitigated operationally, since the cameras run only when the Moon is below 20\textdegree\ elevation when it is substantially illuminated or within a week either side of new moon. We do not apply a further correction for lunar phase.

\section{Synthetic Modelling and Detection Efficiency}
\label{sec:synthetic}
In principle, a meteor appearing in three or more frames should be detectable. In practice, detectability depends on multiple factors beyond brightness and angular speed. These include frame-to-frame motion (segment length), total number of segments, track position angle (angle of track relative to sensor column direction), detector location, light-curve shape, and peak magnitude. We measure the combined effect of these directly, by injecting synthetic meteors of known peak magnitude into real imagery and recovering them with the operational pipeline, rather than by modelling the pipeline analytically.

\subsection{Synthetic image construction}
To model the performance of DetectionApp, synthetic meteors are injected into real EMCCD imagery, preserving spatially varying noise, background structure, and stellar crowding. Stars are extracted from a reference image using SExtractor \citep{Bertin1996} to construct an interpolated star field, onto which synthetic meteor tracks -- generated from a normalized light curve and scaled to a desired peak magnitude (Eq.~\ref{eq:fluxscalar}) -- are added.

\begin{equation}
S = \frac{10^{-0.4\,(M_{\mathrm{peak}}-{\rm offset})}}{C}
\label{eq:fluxscalar}
\end{equation}

\noindent where $M_{\mathrm{peak}}$ is the desired peak magnitude, {\it offset} is the photometric zero-point, and $C$ is the summed counts of the brightest segment. Each segment is convolved with a PSF kernel before being added to the star field; comparison with real EMCCD imagery shows that a Moffat kernel reproduces the observed PSF wings substantially better than a Gaussian kernel, consistent with the under-sampled, spherically-aberrated f/1.2 optics used here (Appendix~\ref{app:synthetic}). The resulting images are passed through the operational DetectionApp pipeline (with bias/flat-field correction already incorporated into the synthetic image) to test detection performance.

\subsection{Flat light curves}
As a first-order test, 10,000 meteors with flat light curves and uniformly distributed position angle, track length (1.3--55 pixels/frame), and number of visible frames were injected into a simulated star field and processed with DetectionApp, scaled to a range of peak magnitudes from 3 to 9 (implementation detail in Appendix~\ref{app:synthetic}). DetApp is found to successfully detect synthetic meteors down to at least magnitude 9, though with increasing uncertainty and a falling success rate: 96\% at magnitude 5, 34\% at magnitude 7, and about 21\% by magnitude 9 (Table \ref{tab:PeakMags}). Failures are concentrated among meteors with the shortest segment lengths (1--2 pixels), near the 1.3-pixel minimum motion cutoff used for these tests (Appendix~\ref{app:synthetic}). 

Note that this is below the 2.0 pixel/frame operational cutoff of Section~\ref{subsec:instrumentalbiases}. The failures between 1.3 and 2.0 pixels/frame are events that the operational pipeline would reject at its motion cutoff before detection is attempted, so the success rates in Table~\ref{tab:PeakMags} slightly understate the efficiency of the operational pipeline for the events that pass that cutoff. The recovered peak magnitudes are also systematically brighter than the input at the faint end (by 0.3 mag at +6 and 0.6 mag at +7, Table~\ref{tab:PeakMags}). This is the expected consequence of a detection threshold selecting the photometric fluctuations which brighten the object in some cases. We do not correct the observed magnitudes for this, but the effect is to flatten the faint end of the cumulative mass distribution. We return to this issue in Section~\ref{subsec:massdist}.

\begin{table}
    \centering
    \caption{Detected peak magnitudes for 10,000 random synthetic meteors as a function of different input magnitudes. --- indicates that the track was detected but no peak magnitude could be measured; the success rate at these magnitudes counts detections only.}
    \label{tab:PeakMags}
    \begin{tabular}{c c c}
        \toprule
         $M_{Synth}$ & $M_{\mathrm{DetApp}}\pm \sigma$ & Success Rate \\
         \midrule
         3 & 3.02 $\pm$ 0.20 & 98.9\% \\
         4 & 3.99 $\pm$ 0.27 & 97.0\% \\
         5 & 4.89 $\pm$ 0.27 & 96.4\% \\
         6 & 5.72 $\pm$ 0.30 & 83.1\% \\
         7 & 6.38 $\pm$ 0.41 & 34.1\% \\
         8 & --- & 21.8\% \\
         9 & --- & 21.0\% \\
         \bottomrule
    \end{tabular}
\end{table}

\subsection{Beta-distribution light curve models}
\label{subsec:betacurves}
\begin{figure}
    \centering
    \includegraphics[width=\textwidth]{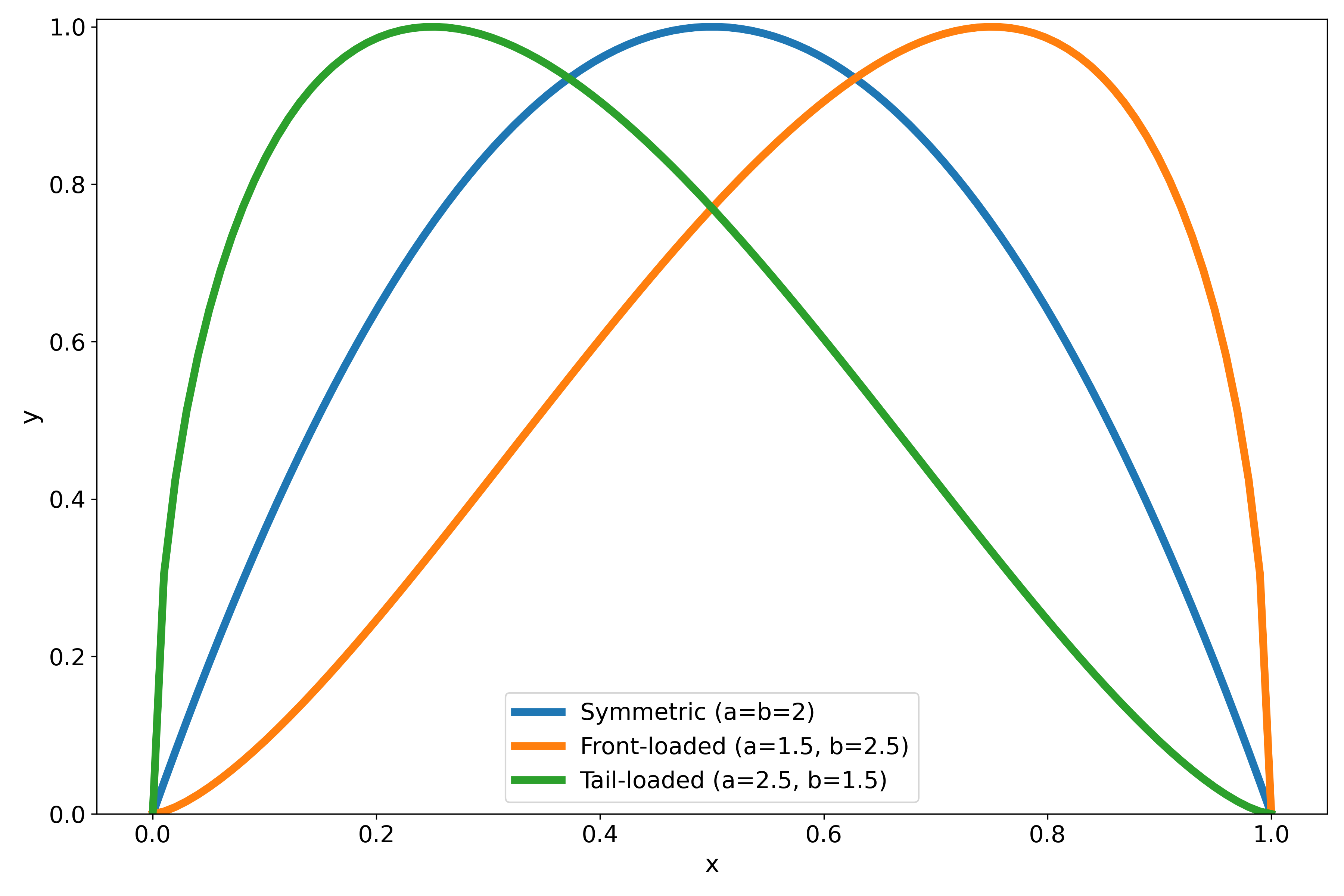}
    \caption{The synthetic light curves in this study are described by beta functions, and classified as symmetric, front-loaded, or tail-loaded.}
    \label{fig:LightCurves}
\end{figure}

Since meteor light curves have a definite minimum and maximum, we describe them with a beta distribution (Appendix~\ref{app:synthetic}) rather than a flat profile, with shape parameters estimated from a training set of observed EMCCD light curves and classified as early-, late-, or symmetric-peaking. We adopt $\alpha=2.5$, $\beta=1.5$ for our default late (front-loaded) light curve (Figure \ref{fig:LightCurves}), which can also represent symmetric ($a=b=2$) and early-peaking ($a=1.5$, $b=2.5$) shapes.

Repeating the magnitude-5, 10,000-meteor test with this more realistic light curve shape increases the failure rate slightly, to 6.6\% (93.4\% success), with most new failures occurring for tracks with only 3 detected segments. This is consistent with the flat-light-curve result above, and with no dependence on track position angle (Appendix~\ref{app:synthetic}).

\subsection{Realistic trajectory simulations and detection efficiency}
Beyond segment length and peak magnitude, detectability depends on light-curve shape (early-, late-, and symmetric-peaking), time of day (which determines the accessible range of the speed distribution), meteor speed (modelled as flat over 11--72 km/s, from which begin height is derived empirically), and meteoroid composition (which shapes the light curve via ablation physics). To treat these together, and to move beyond idealized flat and beta light curves, we adapt the ShowerSim code from the Western Meteor Python Library \citep{Vida2020-MC1} to generate two-station synthetic meteors over a hemispherical grid of radiants at three representative times of day (6~am, midnight, 6~pm), with per-radiant velocity bounds computed from the WMPL Orbit code (implementation detail in Appendix~\ref{app:synthetic}). These realistic trajectories are injected into real, meteor-free imagery and processed identically to the flat and beta tests above.

\begin{figure}
    \centering
    \includegraphics[width=\textwidth]{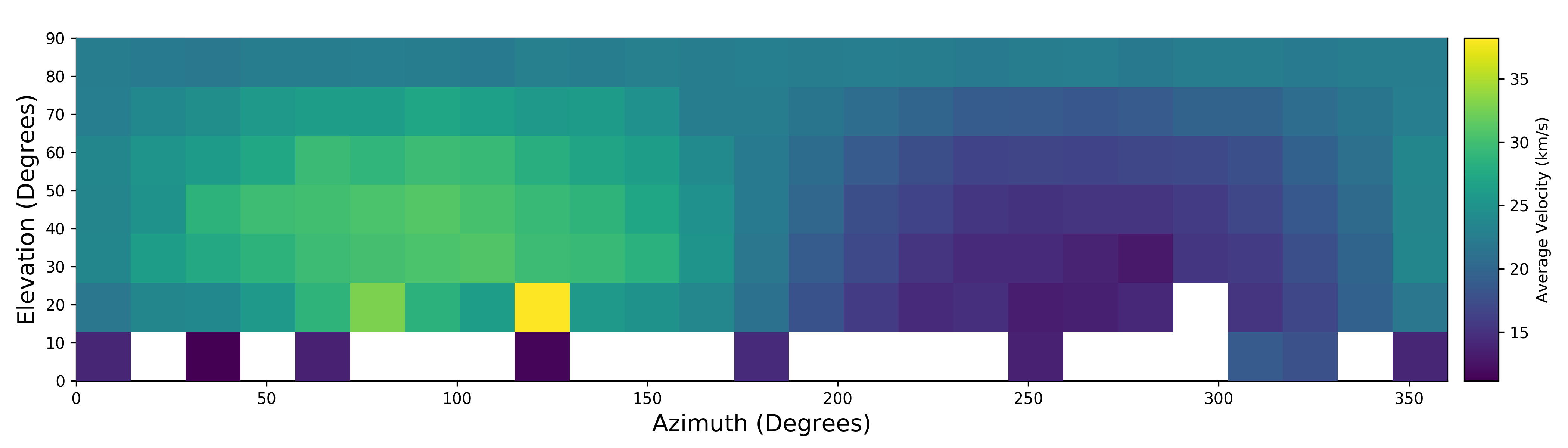}
    \caption{Plot of the average velocities of the modeled meteors observable by the F camera pair with radiants distributed across a $1^{\circ}$x$1^{\circ}$ grid. }
    \label{fig:SimulatedAvVelAltAz}
\end{figure}

The recovery fractions from these realistic trajectories match those of the flat-light-curve test in Table~\ref{tab:PeakMags}. The values are close to 100\% for meteors brighter than about magnitude 5, falling to 34\% by magnitude 7 and 21\% by magnitude 9. This means the lightcurve shape is not a strong selection bias on its own. We do not tabulate them separately as they are also consistent with the real data. Radiant elevation does matter. For example, for the F camera pair (Figure \ref{fig:SimulatedAvVelAltAz}), radiants above about 30\textdegree\ elevation are detected with near-100\% efficiency, while lower-elevation radiants are increasingly underrepresented.

To further probe how meteoroid composition shapes detectability through the light curve, we additionally simulated iron-rich, silicate-rich (Draconid-like), and cometary (Perseid-like) light curves using MetSim, varying density, ablation coefficient, and begin height between compositional classes (parameter ranges in Appendix~\ref{app:synthetic}). More than a million such synthetic meteors were generated in total; the resulting radiant-dependent detectability follows the same elevation trend as Figure \ref{fig:SimulatedAvVelAltAz}, indicating that the geometric detection-efficiency framework developed above is not strongly sensitive to the compositional assumptions and hence lightcurve shape.

These results also account for the peak-magnitude deficit of Section~\ref{subsec:limitingmag}. A meteor whose peak is near +8 spends only a few frames above the detection threshold, so it must pass the three-frame minimum and the SNR test on its faintest segments to be detected. In contrast, a +5 meteor carries its +9 to +10 end segments as extensions of a track already established on the bright portion of the light curve. The stellar limit and the faintest-segment limit therefore coincide near +10, while the peak-magnitude limit is set by the number of frames a meteor spends within about 2 magnitudes of that limit. For the light-curve shapes of Section~\ref{subsec:betacurves} this is only a few frames at +8. The 21\% recovery at +8 and +9 in Table~\ref{tab:PeakMags} is dominated by a small fraction of events whose geometry gave unusually long tracks.

Together with the segment-length correction identified above, these results define the detection-efficiency framework applied to the observational results in Section~\ref{sec:results}.

\subsection{Application of the corrections}
\label{subsec:application}
The corrections of Sections~\ref{sec:biases} and \ref{sec:synthetic} are applied to the pre-2025 analysis set as follows. Each meteor track is assigned to a cell of the bias-correction volume by its begin, peak and end positions, and its weight is the product of two factors. The first is the collecting-area ratio of Section~\ref{subsec:geometricbiases} for the height of the cell. The second is an areal detection efficiency, found by normalizing the two-dimensional histogram of meteor positions in each height slice to its maximum (so that a cell in which meteors are recorded at half the peak rate carries twice the weight), which corrects for the uneven sensitivity across the overlap region. Three further corrections are characterized in this paper but not applied, namely the inverse of the magnitude-dependent detection efficiency $\epsilon(M_{\mathrm{peak}})$ of Table~\ref{tab:PeakMags}, the radiant-elevation efficiency of Figure~\ref{fig:SimulatedAvVelAltAz} and the speed-dependent radiant-exclusion cone of Figure~\ref{fig:RadiantOffsetVsSpeed}. Masses are derived from the range-normalized peak magnitude and speed with a constant luminous efficiency of 0.7\%. The mass-normalized velocity distribution (Figure~\ref{fig:MassNormalizedVelocityDistribution}) is the weighted count of meteors with $m > 10^{-9}$ kg in 1 km s$^{-1}$ bins, normalized to its value at 20 km s$^{-1}$. We note that the sample is complete only above $\approx 10^{-7}$ kg.  The conversion from the magnitude-limited to the mass-limited sample follows \citet{Erickson1968}.

The flux of Figure~\ref{fig:MeteoroidFluxSporadics} divides the weighted cumulative counts by the collecting area at 100 km height and by the total effective observing time between 2016--2024, and is scaled to the cross-section of the Earth without gravitational focusing. This produces an equivalent impacts per year over the entire Earth. 

\section{Results}
\label{sec:results}

\subsection{Data set}
\label{subsec:dataset}
Five datasets  are referred to in what follows, and we define them once here rather than restating them in the individual figure captions.

\begin{itemize}
\item \textbf{Total detections.} More than 1,696,000 unique meteors have been detected since the cameras began collecting data. The vast majority are single station and not correlated with events seen at a second site. Many may also be false detections, so this figure should be viewed as an upper limit to the number of real meteors recorded.
\item \textbf{Two-station orbits.} 194,370 of these are two-station events from which orbital information can be derived, spanning 2016 to 2026. Of these, roughly 80\% began and ended in both fields; only these events are carried forward into the analysis set below.  No further quality criteria are applied, since only 2.5\% of these events are observed in fewer than 5 frames and fewer than 1.4\% have a velocity uncertainty greater than 0.5 km s$^{-1}$.
\item \textbf{The pre-2025 analysis set.} Every distribution presented below uses the 151,355 two-station meteors observed before 2025, comprising 135,585 sporadic and 15,770 shower-associated events. Shower association follows the methodology and shower catalogue of the Global Meteor Network \citep{Vida2021-GMN}. Meteors not associated with any stream are treated as sporadic.
\item \textbf{The CMOR-simultaneous subset.} About 23,000 of the two-station meteors were also detected by CMOR. This subset is not analysed here. Part of this set has been examined by \citet{Campbell-Brown2026Correcting}, and the remainder is reserved for a separate radar--optical comparison.
\item \textbf{The post-upgrade set.} Approximately 16,000 two-station detections have been made in the 85 mm configuration over an initial three-month period (\S\ref{subsec:lensupgrade}).
\end{itemize}

\begin{figure}
    \begin{subfigure}{0.5\textwidth}
        \includegraphics[width=0.95\textwidth]{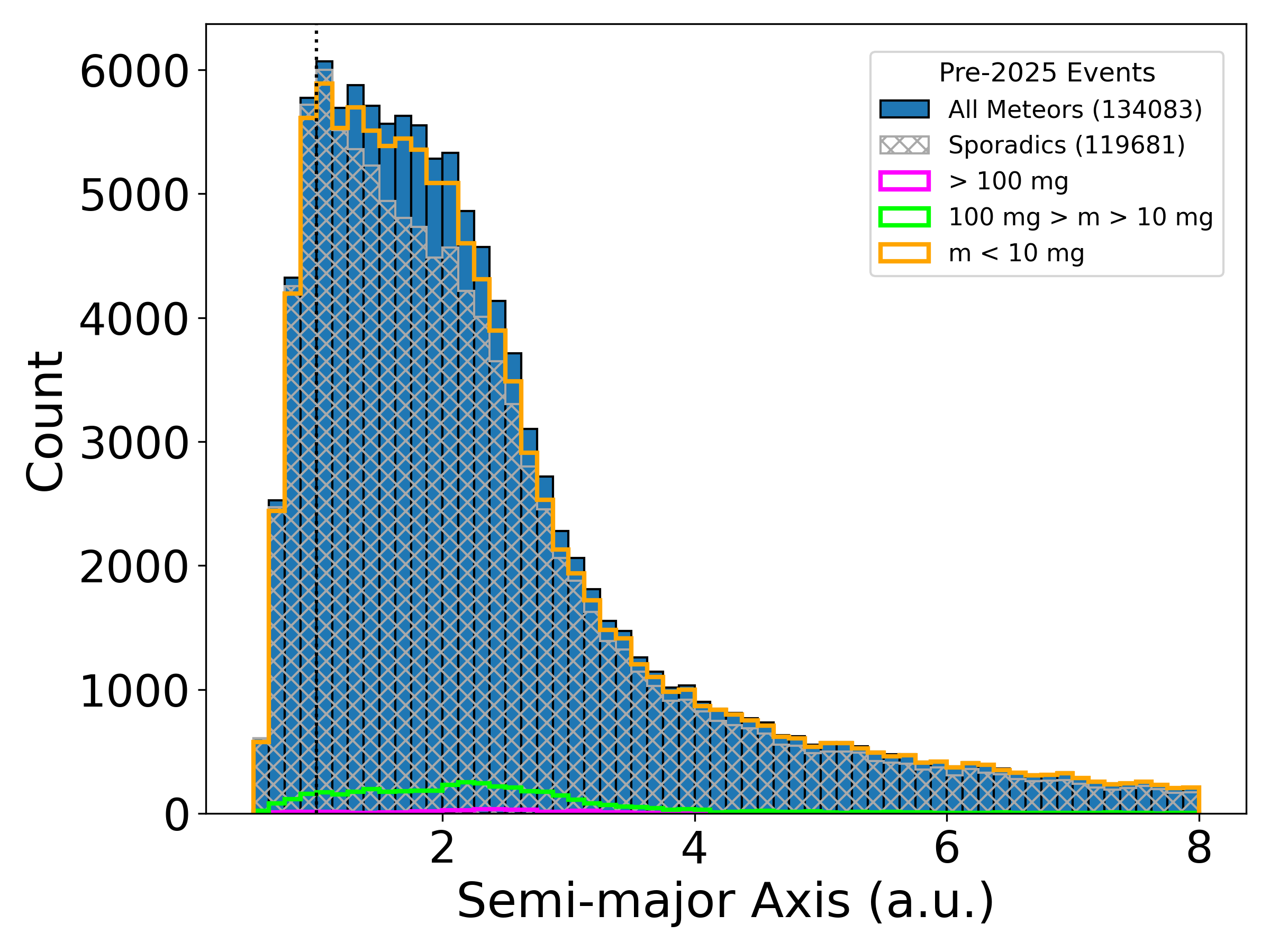}
        \caption{}
        \label{fig:SemimajorDistribution}
    \end{subfigure}
    \hfill
    \begin{subfigure}{0.5\textwidth}
        \includegraphics[width=0.95\textwidth]{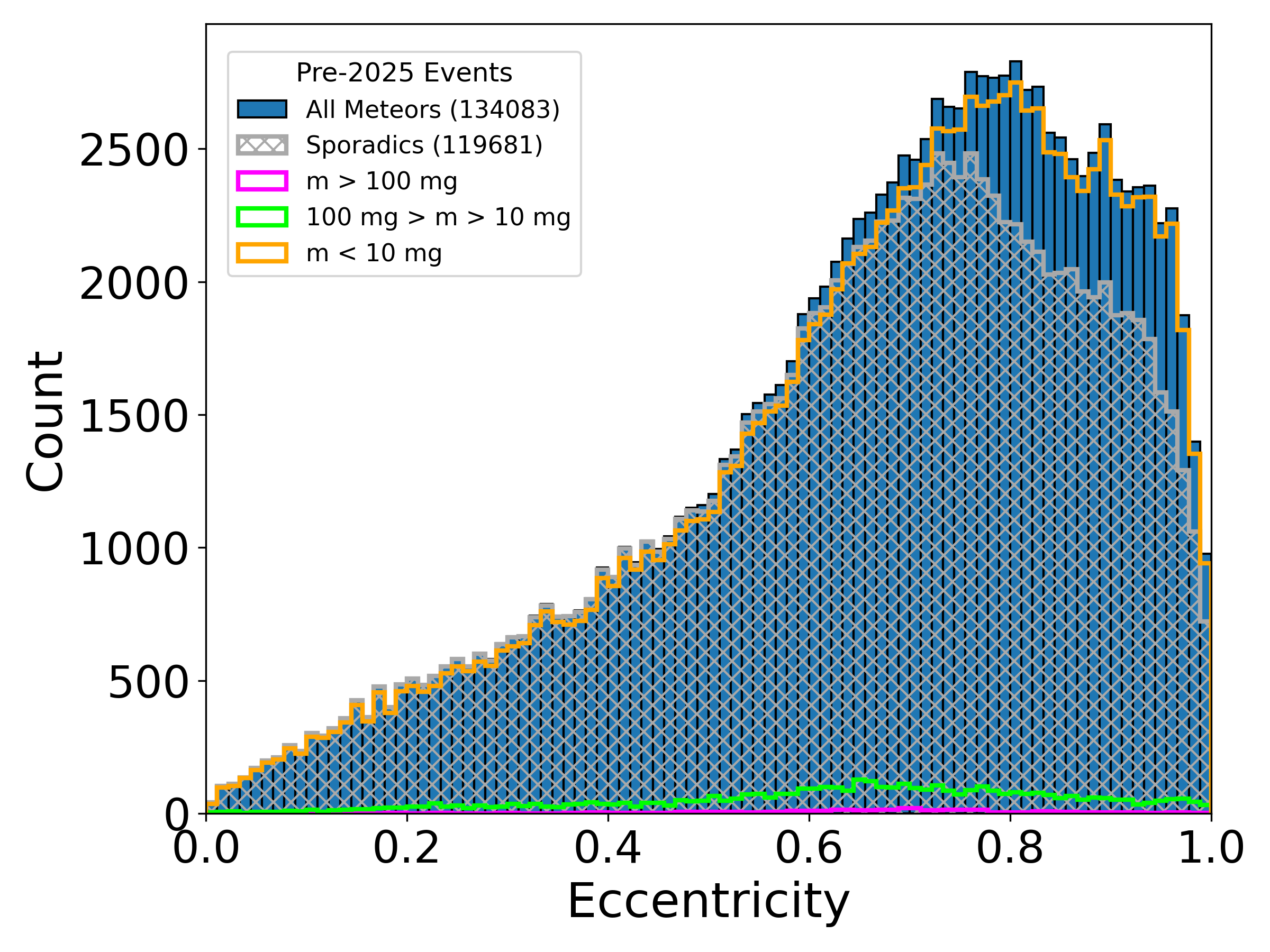}
        \caption{}
        \label{fig:EccentricityDistribution}
    \end{subfigure}
    \medskip
    \begin{subfigure}{0.5\textwidth}
        \includegraphics[width=0.95\textwidth]{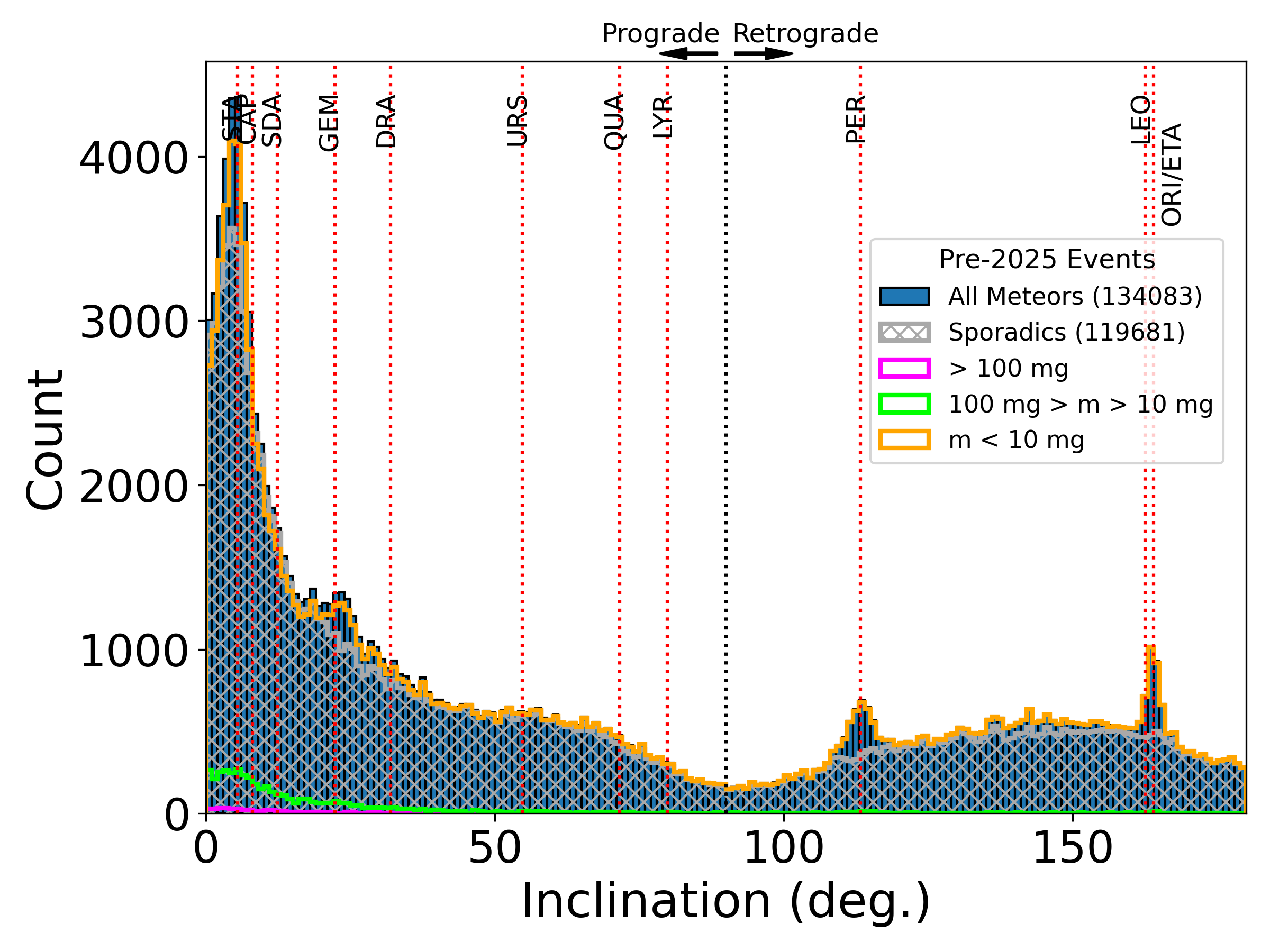}
        \caption{}
        \label{fig:InclinationDistribution}
    \end{subfigure}
    \hfill
    \begin{subfigure}{0.5\textwidth}
        \includegraphics[width=0.95\textwidth]{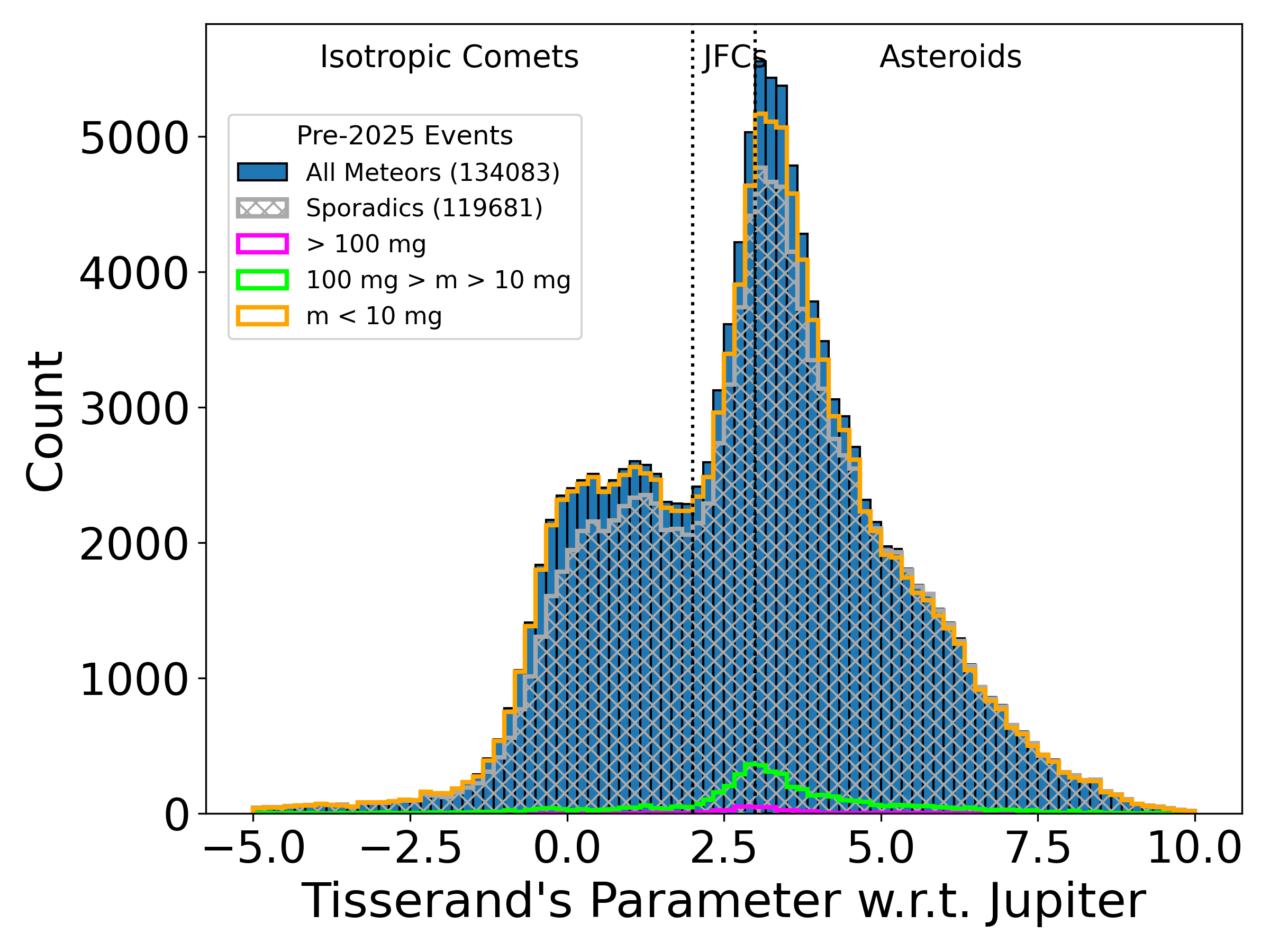}
        \caption{}
        \label{fig:TjDistribution}
    \end{subfigure}
\caption{(a) Pre-2025 semi-major axis distribution, (b) Pre-2025 eccentricity distribution, (c) Pre-2025 inclination distribution, (d) Pre-2025 Tisserand parameter distribution.}
\label{fig:SelectOrbitalElements}
\end{figure}

The semi-major axis, eccentricity, inclination and Tisserand-parameter distributions of the pre-2025 analysis set are shown in Figure~\ref{fig:SelectOrbitalElements}; the corresponding distributions for the shower-only and mass-limited subsets, and the sun-centred radiant plots, are given in Supplementary Material SM2--SM5 and SM7.

\subsection{Raw speed distribution}
\label{subsec:speeddist}
\begin{figure}
    \centering
    \includegraphics[width=\textwidth]{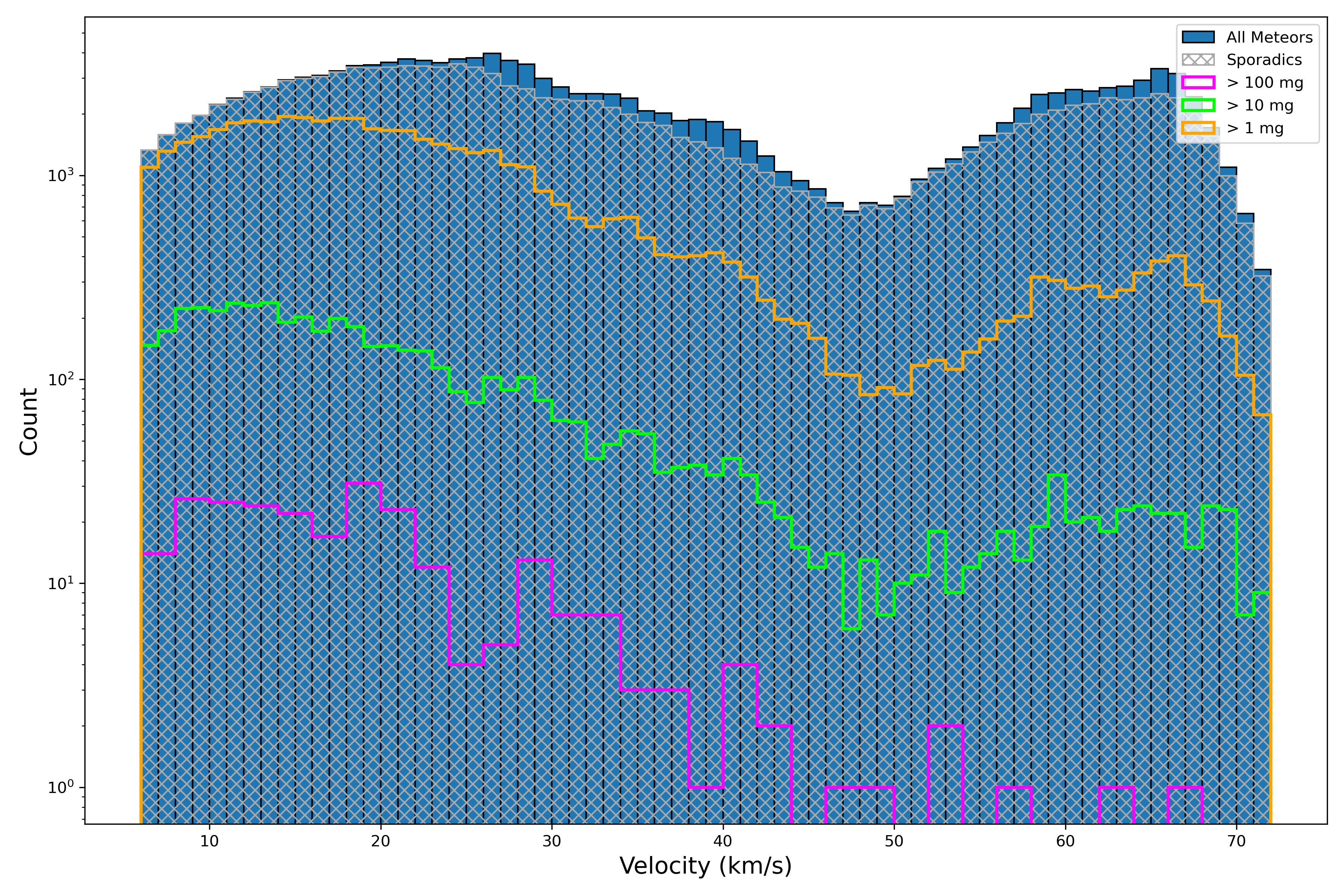}
    \caption{Geocentric speeds of the 151,355 two-station CAMO EMCCD meteors in the pre-2025 analysis set, uncorrected for systematic biases, on a logarithmic count axis. The gray hatched region represents sporadic meteors, while the coloured curves give the distributions for three different mass bins all assuming a constant luminous efficiency of 0.7\%. The log axis shows the distribution of the large mass (\textgreater 100 mg) bin and the apparent lack of larger meteoroids at high speeds in this dataset, a consequence of the deeper sampling into the power law mass distribution at high speeds.}
    \label{fig:RawSpeedLogDist}
\end{figure}

Figure \ref{fig:RawSpeedLogDist} shows the geocentric velocity distribution for all meteors in the pre-2025 analysis set, together with the \textgreater 1 mg, \textgreater 10 mg and \textgreater 100 mg mass-limited subsets, plotted on a logarithmic count axis so that the largest mass bin remains visible. Every prominent feature corresponds to the expected speed of a known stream \citep{Brown2008Canadian}. The most intense low-velocity enhancement lies at 28--30 km/s and is dominated by the Southern and Northern Taurids with a minor contribution from the $\alpha$-Capricornids. The former's breadth reflects the extended duration, dual-branch structure and intrinsic dispersion of the Taurid complex \citep{Steel1991Taurid, Egal2022Synthesis}. Optical systems are particularly sensitive to Taurid meteoroids because of their relatively large sizes and long duration which explains the dominance of this feature. 

A second peak at $\sim$34--36 km/s is the Geminids \citep{Jenniskens2006Parent}, shifted systematically toward higher measured speeds in the manner reported previously for optical work (early deceleration prior to luminous onset, combined with the modelling assumptions used in optical trajectory reconstruction, are the likely causes -- \citet{Vida2018Preatmosphere}; \citet{Egal2017Challenge}), and similar offsets are found when optical and radar Geminid speeds are compared \citep{Brown2008Canadian}. The strong peak at 58--62 km/s is the Perseids, and its narrowness indicates both low intrinsic dispersion and small velocity uncertainties \citep{Brown1998Perseid,Jenniskens2016Established}. Above this, the 65--70 km/s feature blends the Orionids ($\sim$66 km/s) and Leonids ($\sim$70 km/s), both Halley-type cometary debris and among the fastest meteors observable from Earth \citep{Ceplecha1998-1}, with a slight skew consistent with the expected separation of the two streams \citep{Jenniskens2006Parent}. Weaker enhancements at 10--15 km/s and 20--22 km/s are attributable to minor showers and diffuse background sources, including the $\kappa$-Cygnids, $\delta$-Leonids and the antihelion complex \citep{Jenniskens2006Parent}.

\begin{figure}
    \centering
    \includegraphics[width=\textwidth]{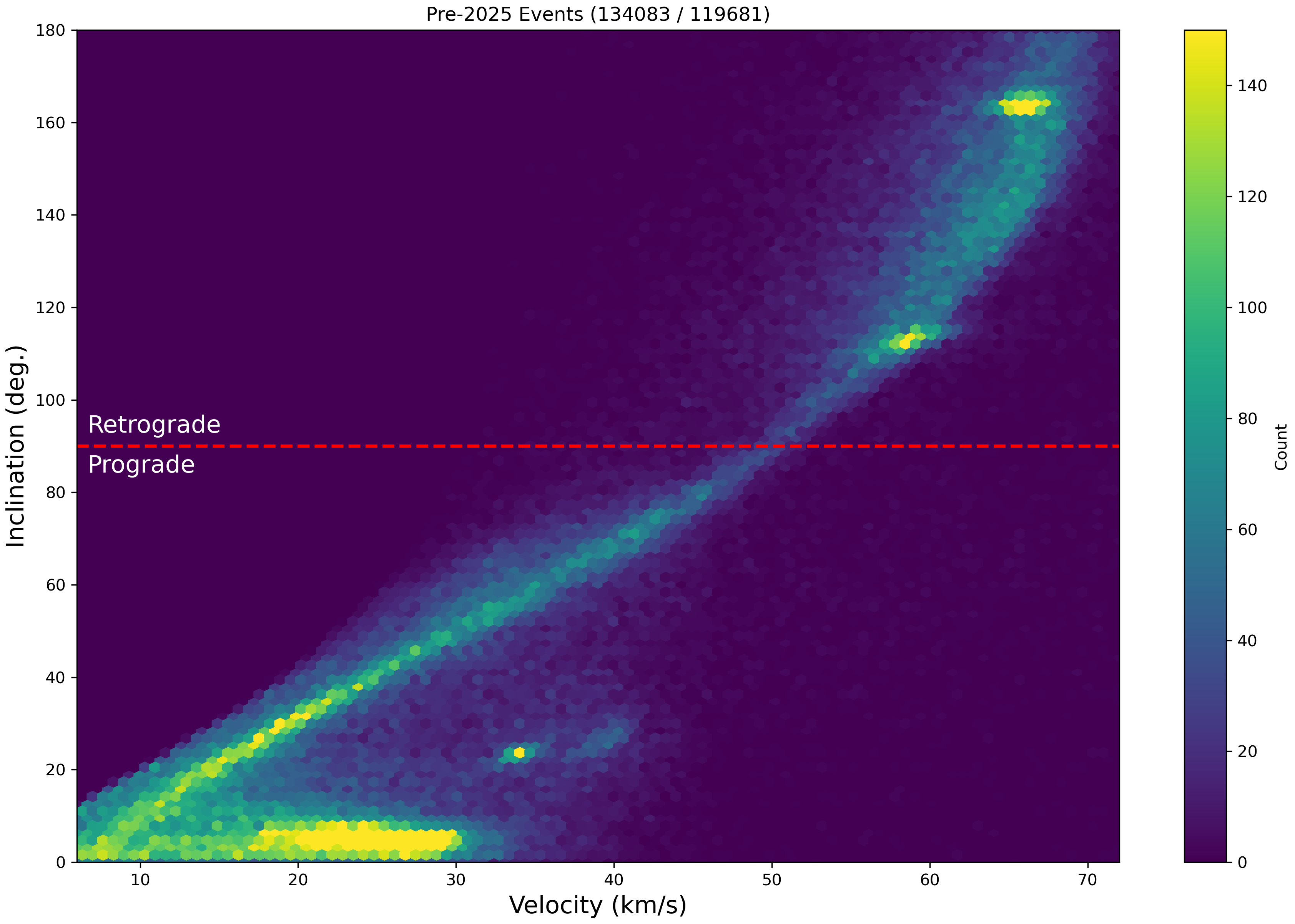}
    \caption{Inclination vs velocity density plot for observed EMCCD meteors. The dense low inclination clustering represents asteroidal and Jupiter-family comet meteoroids. Above $\sim$50\,km\,s$^{-1}$, the population is represented mainly by high-inclination, long-period and Halley-type cometary sources. Inclinations greater than 90\textdegree\ indicate retrograde motion.}
    \label{fig:InclSpeedPlot}
\end{figure}

The mass-limited subsets reproduce the structure of the full distribution, with increasing statistical noise at the higher mass thresholds as the sample sizes fall. Note that the Taurid, Geminid and Perseid peaks persist across all mass bins, which indicates that the EMCCD system samples these streams over a wide and overlapping mass range (consistent with earlier CAMO analyses of shower mass indices and luminous efficiencies -- \citet{Blaauw2011}). The corresponding inclination--velocity density distribution (Figure \ref{fig:InclSpeedPlot}) shows the expected transition from low-inclination asteroidal and Jupiter-family cometary sources at low speed to high-inclination, long-period and Halley-type sources above $\sim$50~km/s. We present these distributions purely as validation rather than as new results.  The recovery of the expected geocentric speeds of the major annual showers, with clearly separated velocity peaks, confirms the velocity measurement and the shower-association method used.

\subsection{Raw begin height distribution}
\label{subsec:heightdist}
\begin{figure}[h]
    \centering
    \includegraphics[width=\textwidth]{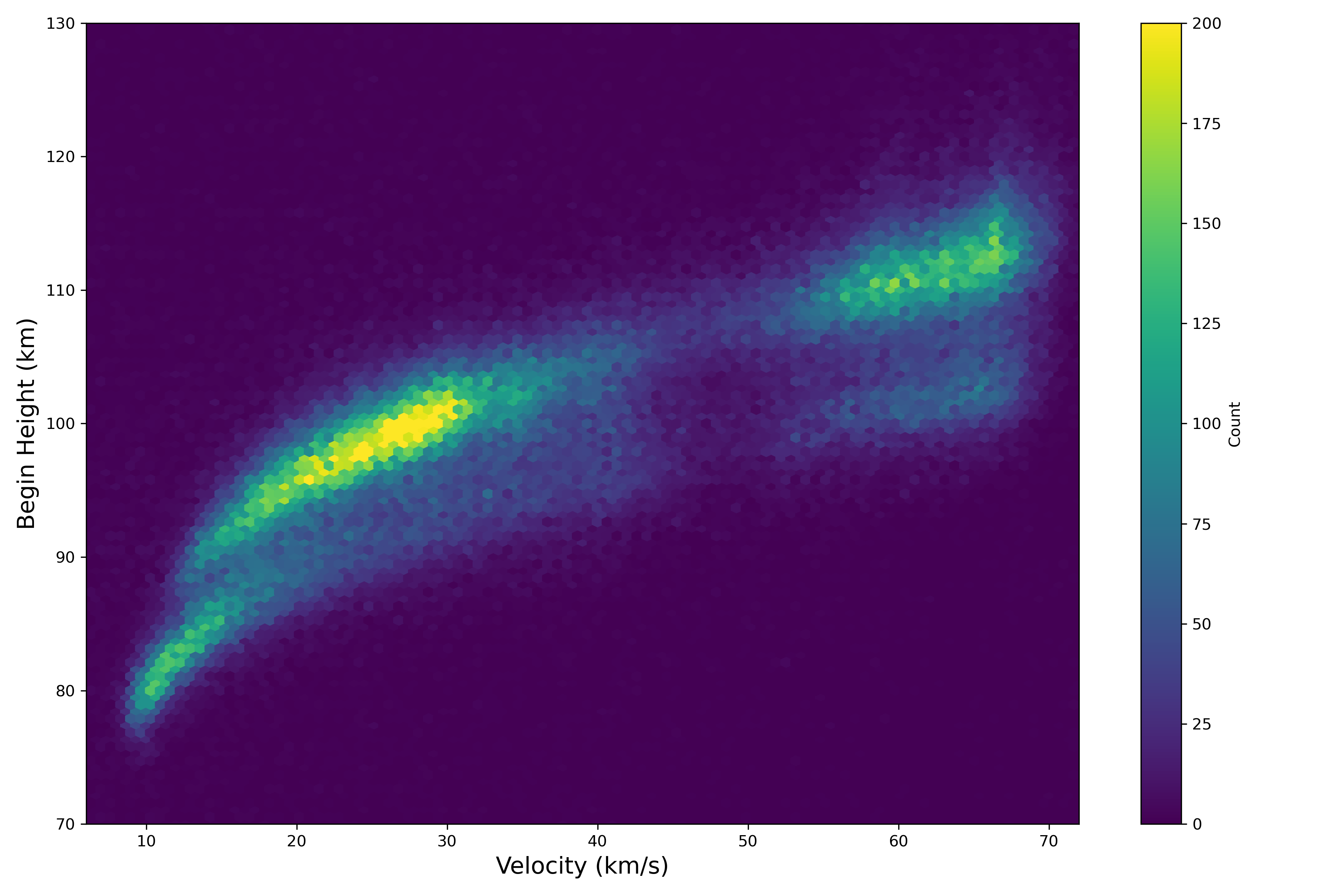}
    \caption{Begin heights as a function of velocity for 151,355 optical meteors observed with the CAMO EMCCD system. The distribution shows a strong correlation between height and velocity. Two branches corresponding to the well known bi-modal differences in meteoroid composition, and structural and thermal properties are observed \citep{Ceplecha1968}.}
    \label{fig:BeginHeightSpeed}
\end{figure}

Figure \ref{fig:BeginHeightSpeed} shows begin height against geocentric velocity for the pre-2025 analysis set. Two branches are present, and the separation between them is the well known bimodal difference in meteoroid composition, structural and thermal properties \citep{Ceplecha1968}. The lower branch, at lower velocity and lower height, is interpreted as denser and stronger asteroidal material and comprises sporadic meteors together with several low- to mid-velocity showers \citep{Ceplecha1998-1}; the upper branch is more friable cometary material, with strong contributions from showers like the Perseids and Leonids. Below 15 km/s the majority of events have begin heights between about 80 and 90 km and occupy the lower, asteroidal branch. Between about 20 and 35 km/s a pronounced density enhancement appears at begin heights of 95--102 km, occupied by the Taurids and Geminids, and the relatively narrow height spread there suggests similar physical properties and entry conditions throughout this velocity regime (note that this places Geminid begin heights near 100 km despite their asteroidal origin and comparatively high material strength, in agreement with previous CAMO and optical network results -- \citet{Koten2006Beginning}). Between 55 and 65 km/s a distinct concentration of events lies between about 108 and 115 km, tightly clustered, reflecting both the well-defined geocentric velocity of the Perseid stream and the high sensitivity of the EMCCD cameras to faint, early-onset events. Above 65 km/s the Orionids and Leonids dominate, with begin heights up to 120 km and increased vertical scatter, consistent with observations of fast meteors where variations in meteoroid mass, structure and fragmentation behaviour become increasingly important at high altitudes \citep{Ceplecha1998-1,Koten2006Beginning}.

Across all velocities the lower envelope of the distribution rises monotonically while the upper envelope scatters more at high speed, a pattern consistent with begin height being set jointly by velocity, meteoroid mass, composition and luminous efficiency, with velocity acting as the primary first-order control \citep{Hawkes1975Dustball,Koten2019Techniques}. There are no abrupt discontinuities in the distribution. We take this as evidence that the faint detection threshold and the trajectory reconstruction method sample the onset of ablation smoothly and consistently, and the distribution as a whole agrees closely with classical ablation theory and with previous optical and radar studies while resolving the high-altitude end substantially better than either.

\subsection{Cumulative mass distribution}
\label{subsec:massdist}
\begin{figure}
    \centering
    \includegraphics[width=\textwidth]{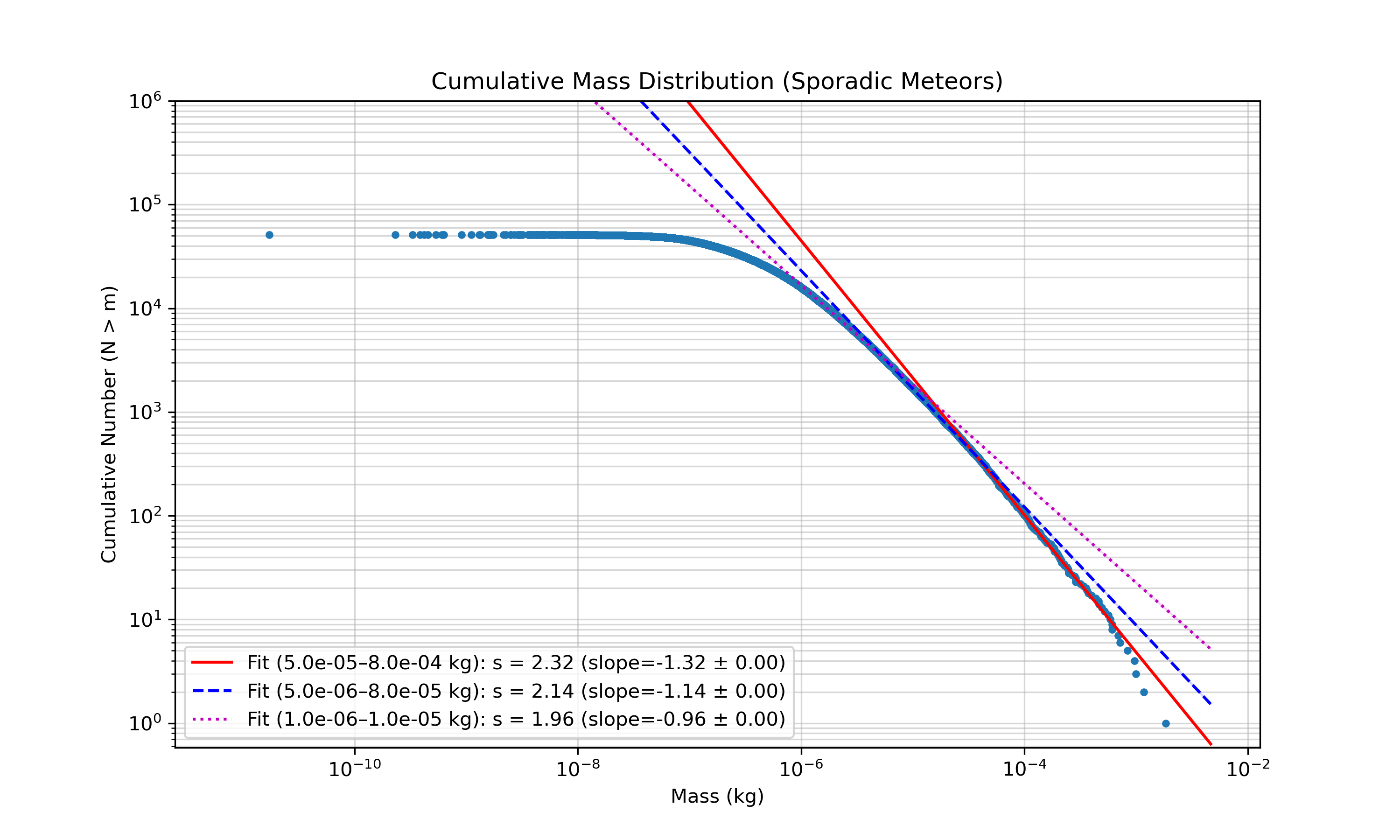}
    \caption{Cumulative mass distribution of meteoroids detected by the EMCCD system between 2016 and the end of 2024. The cumulative number of meteors with mass greater than m, N(\textgreater m), is shown as a function of mass on logarithmic axes. The distribution exhibits an approximately power-law behaviour over several decades in mass, with clear evidence for slope variation across the sampled range.}
    \label{fig:CumulativeMassDist}
\end{figure}

Three independent power-law fits of the form $N(> m) \propto m^{-(s-1)}$ were performed over restricted mass intervals to quantify changes in the cumulative slope and corresponding mass index s (Figure \ref{fig:CumulativeMassDist}) of the cumulative number versus meteoroid mass. In the high-mass interval ($5.0 \times 10^{-5}\text{--}8.0 \times 10^{-4}$ kg; solid line), the best-fit mass index is s=2.32, corresponding to a cumulative slope of -1.32. Over intermediate masses ($5.0 \times 10^{-6}\text{--}8.0 \times 10^{-5}$ kg; dashed line), the fitted index decreases to s=2.14 (slope = -1.14). At lower masses ($1.0 \times 10^{-6}\text{--}1.0 \times 10^{-5}$ kg; dotted line), the slope further shallows to s=1.96 (slope = -0.96). The fits are least-squares fits to $\log N$ vs $\log m$, and the formal uncertainties on $s$ are of order 0.2; the dominant uncertainty is not statistical but the luminous efficiency used to assign masses (Section~\ref{subsec:application}).

The progressive steepening of the cumulative distribution toward higher masses indicates that the meteoroid population sampled by the EMCCD system is not well described by a single power law across the full mass range. Instead, the data are consistent with a broken or continuously varying mass index, a behaviour commonly reported in optical and radar meteor surveys \citep[e.g.,][]{Ceplecha1998-1,Blaauw2011,Pokorny2016Reproducible} and predicted by collisional cascade models of the interplanetary meteoroid complex \citep[e.g.,][]{Dohnanyi1969, Grun1985}.

The flattening of the distribution at the lowest masses may reflect residual detection incompleteness near the limiting sensitivity of the EMCCD system, together with the 0.3--0.6 mag bright bias of the recovered magnitudes near the limit (Table~\ref{tab:PeakMags}), which shifts faint events to higher mass, while the increased scatter at the highest masses is attributable to small-number statistics. Overall, the measured mass indices ($s\approx 1.96\text{--}2.32$) fall within the range typically inferred for the sporadic meteoroid complex at Earth \citep{Pokorny2016Reproducible}, indicating that the EMCCD dataset provides a statistically robust characterization of the meteoroid mass distribution over the $\approx 10^{-6}\text{--}10^{-3}$ kg regime.

\subsection{Debiased mass-normalized velocity distribution}
\label{subsec:debiasedvel}
\begin{figure}
    \centering
    \includegraphics[width=\textwidth]{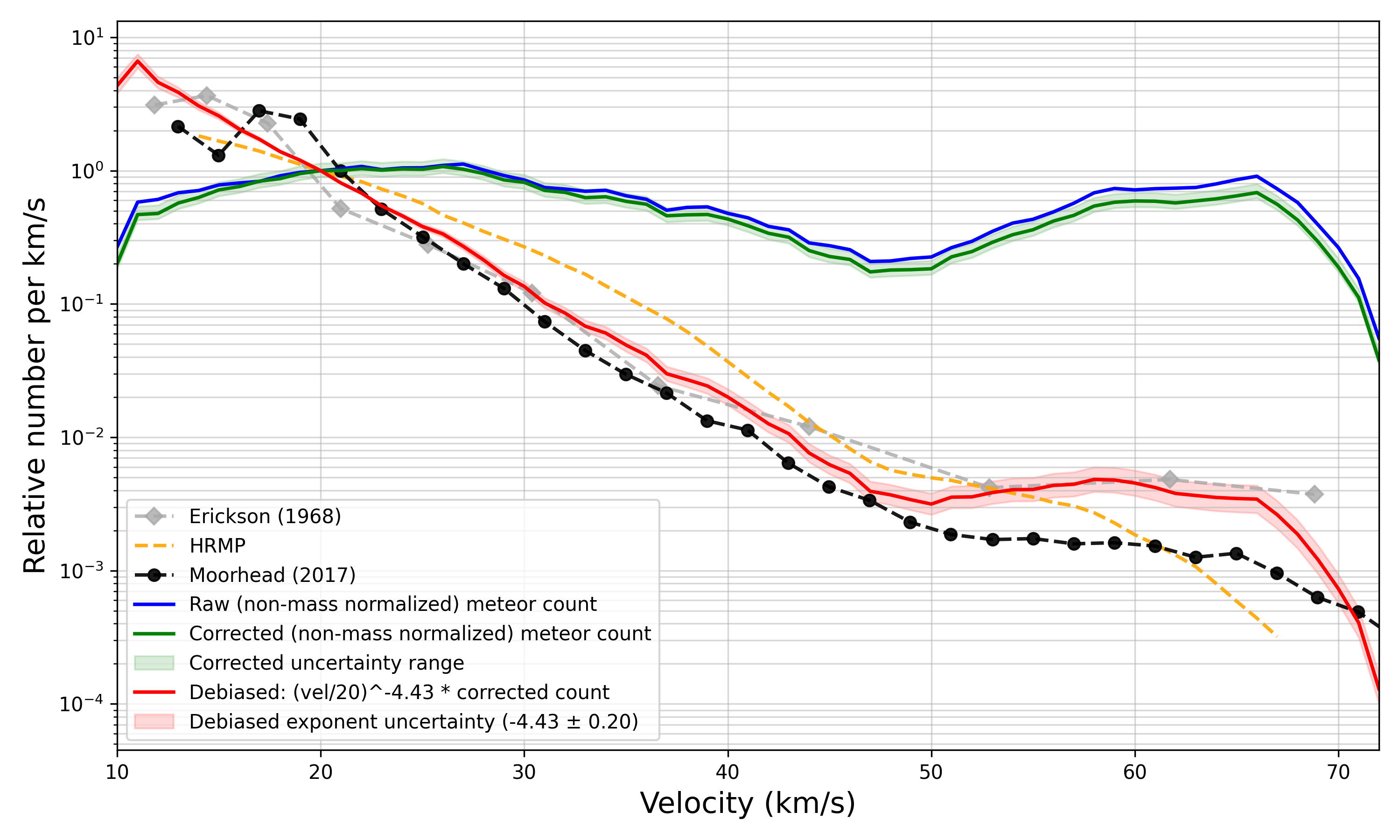}
    \caption{Mass-normalized velocity distribution of meteors observed by the EMCCD system (2016-2024). The blue curve shows the raw relative meteor counts per km $s^{-1}$, while the green curve shows the distribution after correction for geometric observational biases. Shaded green regions indicate the propagated uncertainty on the corrected counts. For comparison, previously published velocity distributions are overplotted: the black curve corresponds to radar measurements from CMOR \citep{Moorhead2017}, the orange curve to the HRMP model, and grey diamonds denote \citet{Erickson1968} from Super-Schmidt optical data. A debiased power-law fit of the form $(v/20)^{-4.43}$ applied to the corrected counts is shown as a dashed line, with the shaded band representing the exponent uncertainty (-4.43 $\pm$ 0.20).}
    \label{fig:MassNormalizedVelocityDistribution}
\end{figure}

The raw EMCCD velocity distribution (Figure \ref{fig:MassNormalizedVelocityDistribution}) exhibits a broad maximum between $\approx 20\text{--}30\,\mathrm{km\,s^{-1}}$, with a secondary enhancement at high velocities ($\approx 55\text{--}65\,\mathrm{km\,s^{-1}}$), and a relative minimum near $\approx 45\text{--}50\,\mathrm{km\,s^{-1}}$. After geometric correction, the overall structure is preserved but with systematically reduced amplitudes at low velocities ($\lesssim 15\,\mathrm{km\,s^{-1}}$) and modest adjustments across the intermediate regime. The corrected distribution peaks near $\approx 25\,\mathrm{km\,s^{-1}}$ at relative values of order unity, declines toward $\approx 45\text{--}50\,\mathrm{km\,s^{-1}}$, and rises again toward $\approx 60\,\mathrm{km\,s^{-1}}$ before sharply decreasing as it approaches the hyperbolic limit ($\approx 70\,\mathrm{km\,s^{-1}}$).

The comparison with prior models reveals both similarities and departures. The \citet{Moorhead2017} curve follows a smoother, monotonic decline with increasing velocity, lacking the pronounced high-velocity enhancement seen in the EMCCD data. The Harvard Radio Meteor Project (HRMP) model similarly decreases more steeply beyond $\approx 30\,\mathrm{km\,s^{-1}}$ and underpredicts the observed high-velocity population \citep{Taylor1995}. \citet{Erickson1968}, using Super-Schmidt optical data overlapping with the EMCCD mass range at the high end shows closer agreement for mass-limited estimates of the relative flux in the intermediate speed regime ($\approx 25\text{--}45\,\mathrm{km\,s^{-1}}$), but diverges at both low and high velocities.

The debiased power-law fit for mass-limited sample with exponent $-4.43$ provides a good representation of the corrected distribution in the intermediate-to-high velocity regime ($\approx 30\text{--}65\,\mathrm{km\,s^{-1}}$), with the uncertainty envelope encompassing most of the corrected counts in this range. Here we use the velocity/mass exponent ratio weighting from \citep{JacchiaVernianiBriggs1967} of 3.89 which when multiplied by our cumulative power law fit of 1.14 in our intermediate mass interval (see Fig.\ref{fig:CumulativeMassDist}) gives our chosen total velocity weighting factor of 4.43 (see \citet{Taylor1995} for a full description of this weighting approach). 

At the lowest velocities ($<20\,\mathrm{km\,s^{-1}}$), however, the observed distribution exceeds the simple power-law extrapolation, indicating either residual observational incompleteness or a distinct dynamical source contribution, enhancing the slow speed population on a mass-weighted basis compared to other surveys. Overall, the EMCCD mass-normalized velocity distribution demonstrates a structured, non-monotonic profile that departs from purely smooth, single-component models and highlights a significant low-velocity meteoroid population excess, particularly compared to comparable earlier optical surveys such as \citet{Erickson1968}.

\subsection{Debiased sporadic meteoroid flux}
\label{subsec:flux}
\begin{figure}
    \centering
    \includegraphics[width=\textwidth]{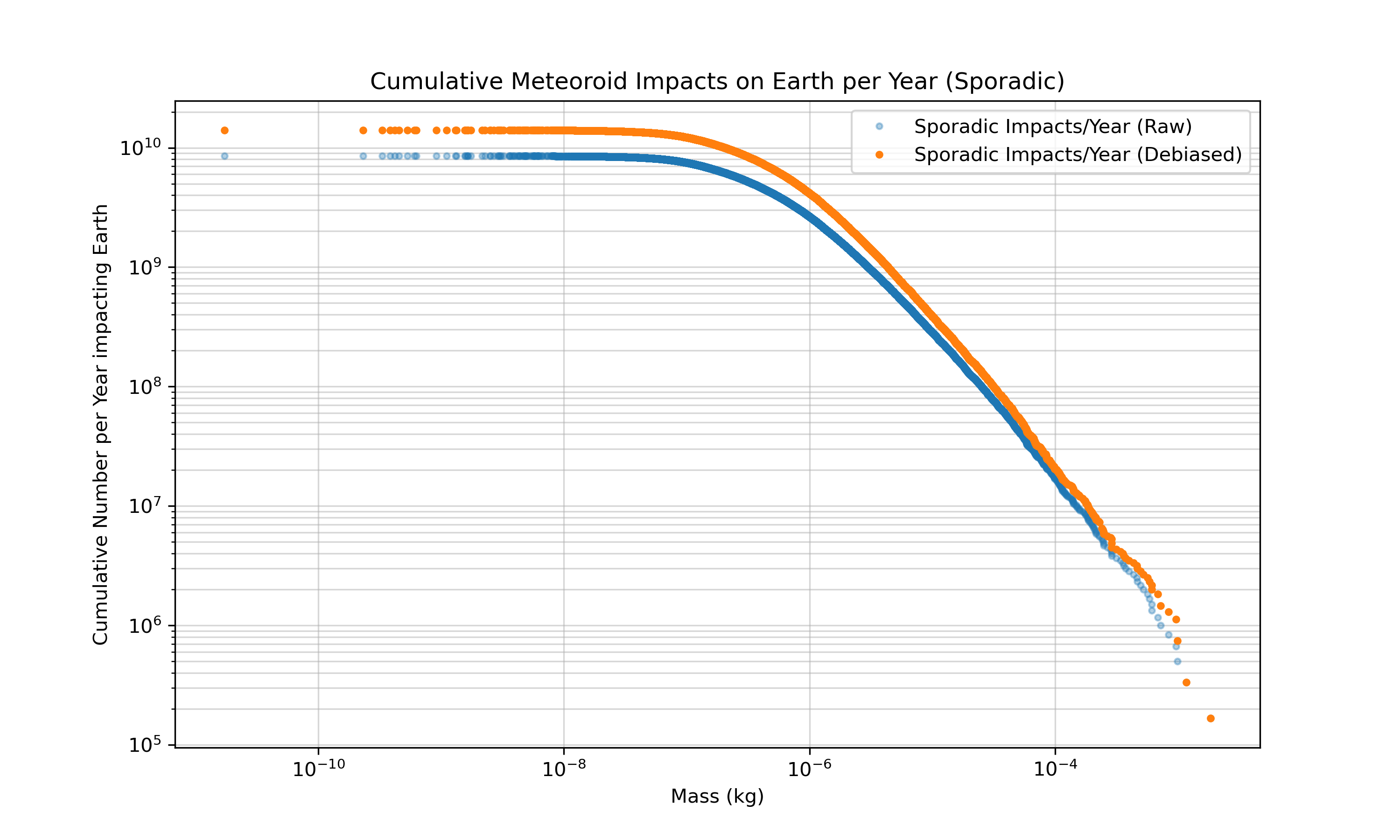}
    \caption{Sporadic meteoroid flux at Earth derived from EMCCD observations collected between 2016 and the end of 2024. The cumulative number of sporadic meteoroids impacting Earth per year with mass greater than $m$ is shown as a function of $m$ (kg) on logarithmic axes. Blue markers indicate the raw counts derived directly from the measured detection rates. Orange markers show the counts after the collecting-area and areal detection-efficiency corrections of Section~\ref{subsec:application}.}
    \label{fig:MeteoroidFluxSporadics}
\end{figure}

The debiased flux (Figure \ref{fig:MeteoroidFluxSporadics}) systematically exceeds the raw flux across the full mass range, reflecting the collecting-area and areal detection-efficiency corrections of Section~\ref{subsec:application}. The mass distribution of sporadic EMCCD meteors follows a characteristic power-law behaviour over several orders of magnitude, with a gradual steepening toward higher masses. This behaviour is consistent with the canonical collisional cascade expectation for interplanetary dust populations and with previous empirical and model-based determinations of the sporadic meteoroid environment \citep[e.g.,][]{Grun1985,LoveBrownlee1993,Ceplecha1998-1}.

The debiased cumulative flux agrees with the \citet{Grun1985} interplanetary flux model to within better than a factor of 2 at $10^{-6}$ kg and at $10^{-4}$ kg (Figure~\ref{fig:MeteoroidFluxSporadics}), well below the level expected from uncertain luminous efficiency alone. Additionally, the slope over $10^{-6}$--$10^{-3}$ kg ($s \approx 1.96$--$2.32$) agrees with the Gr\"un slope of 2.3--2.34 in the same interval. Deviations at the lowest masses likely reflect residual sensitivity limits and uncertainties in luminous efficiency and mass--magnitude conversion, while scatter at the highest masses is dominated by small-number statistics.

The multi-year duration of the dataset minimizes seasonal and short-term variability in the sporadic background, yielding a robust estimate of the time-averaged sporadic flux at Earth orbit over the 2016--2024 interval. These results provide an independent optical constraint on the meteoroid mass distribution across the $\approx 10^{-7}\text{--}10^{-3}\,\mathrm{kg}$ range and can be directly compared with radar, in situ dust detector, and previous optical surveys.

\section{Discussion}
\label{sec:discussion}

\subsection{Comparison with other CAMO optical systems}
\label{subsec:systemcomparison}
\begin{figure}[h]
    \centering
    \includegraphics[width=\textwidth]{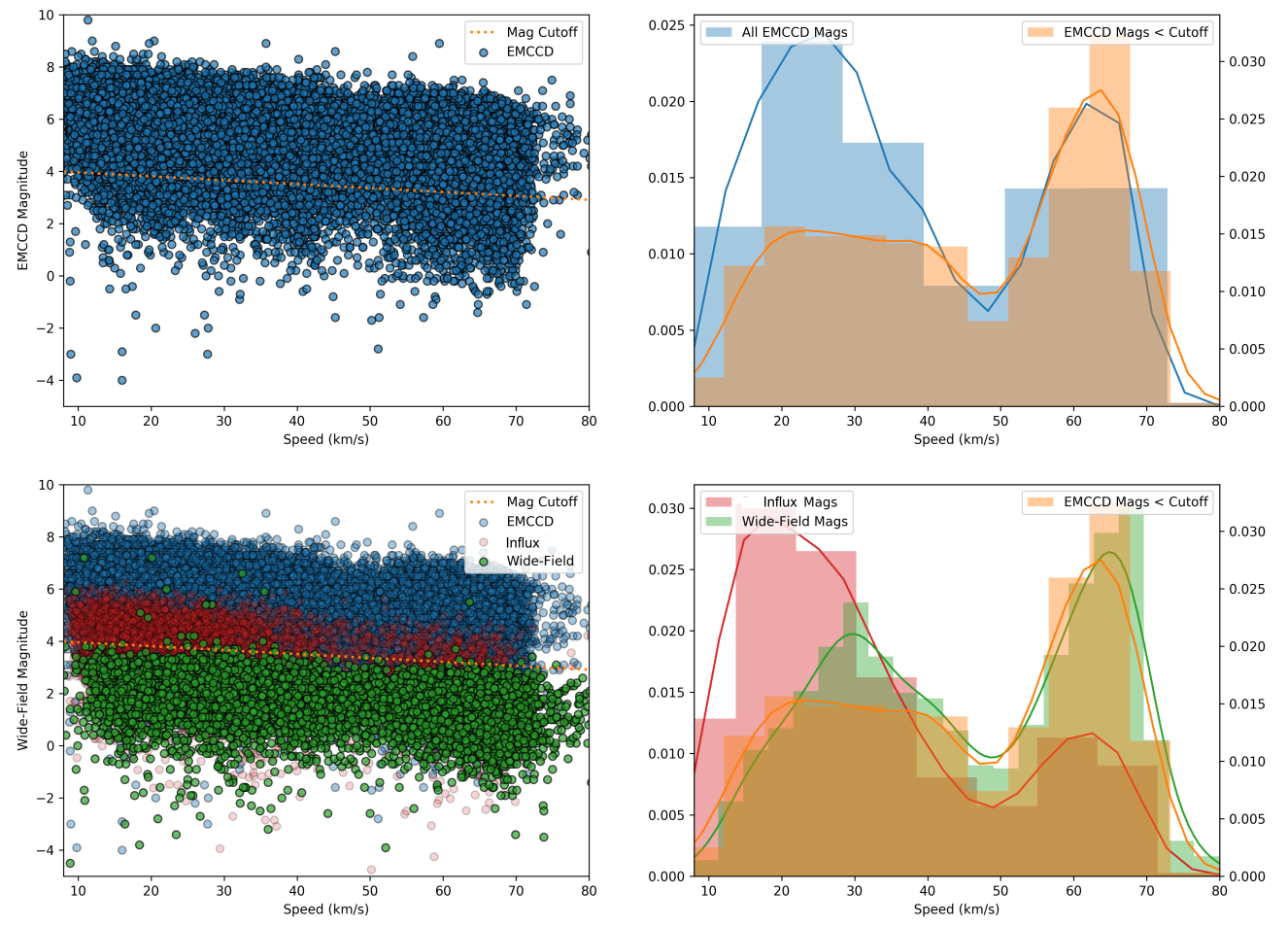}
    \caption{EMCCD data plotted against the Influx and Wide-Field cameras of the CAMO systems.  The full magnitude / speed plot (upper left) shows a peak magnitude trend that decreases with increasing speed. The Influx and Wide-Field camera data both show brighter magnitude limits (lower left). To compare the EMCCD to Wide-Field camera, a magnitude limit is applied as in the lower-right panel.}
    \label{fig:EMCCD-Romulan-Klingon}
\end{figure}

In addition to the EMCCD cameras, the WMPG also operates several other optical systems, two of which provide a baseline against which to measure EMCCD performance. The Wide-Field tracking cameras are integral to the CAMO meteor tracking system and are responsible for providing the feedback to drive the tracking galvanometers; although they use Gen-III intensifiers, their limiting magnitude suffers somewhat, likely due to thermal and shot noise. The Influx camera has a fainter meteor limit but a lower temporal resolution due to its relatively low frame rate. In general the three systems differ from each other by 1--2 magnitudes: the Wide-Field limit is about M=5.5, Influx about M=6.5, and the EMCCDs currently detect meteors as faint as M=8 (Figure \ref{fig:EMCCD-Romulan-Klingon}, Table \ref{tab:SystemComparison}). In terms of spectral response the EMCCDs approximate the Gaia G band, while the intensified cameras are relatively more blue-sensitive with a broad, flat peak out to about 900 nm and essentially zero response beyond 950 nm (Appendix~\ref{app:biasderivations}).

\begin{table}
    \centering
    \begin{tabular}{c c c c}
         & Wide-Field & Influx & EMCCD \\
         \hline
         Intensifier & Gen 3 ITT FS9910 & Gen 3 ITT FS9925 & None \\
         Camera & AVT GX1050 & PCO 1600 & NuVu \\
         Resolution & 1024x1024 & 1600x1200 & 1024x1024 \\
         Pixel size & 5.5 $\mu$m & 7.4 $\mu$m & 13 $\mu$m \\
         Optics & 25 mm f/0.85 & 50 mm f/0.95 & 50 mm f/1.2\\
         Binning & 1x1 & 1x1 & 2x2 \\
         Plate scale & $45^{\prime\prime}$ & $31^{\prime\prime}$ & $103^{\prime\prime}$ \\
         Field-of-view & 28$^{\circ}$ & 20$^{\circ}$ & 14.7$^{\circ}$ x14.7$^{\circ}$ \\
         Frame rate & 100 & 20 & 32\\
         Stellar limit & 7.5 & 8.5 & 10.5 \\
         Meteor peak limit & 5.5 & 6.5 & 8 \\
         \hline
    \end{tabular}
    \caption{Characteristics of the CAMO systems.}
    \label{tab:SystemComparison}
\end{table}

The ability to routinely detect meteors down to $\approx$8th magnitude extends the sampled mass range significantly below that accessible to intensified wide-field systems, while maintaining sufficient frame rate to resolve meteor dynamics. Differences in spectral response between the EMCCD and intensified systems may introduce subtle selection effects, particularly for meteors with unusual emission spectra, but these are secondary compared to the dominant effects of limiting magnitude and temporal resolution. The EMCCD systems therefore occupy a complementary observational niche, bridging the gap between high-sensitivity narrow-field instruments and wide-area survey systems.

\subsection{The debiased velocity distribution and sporadic flux}
\label{subsec:discussflux}

The EMCCD systems operating at the Elginfield Observatory and Tavistock radar sites have now produced a large, homogeneous dataset of more than 194,000 meteoroid orbits spanning nearly a decade (2016--2026). This combination of high sensitivity, moderate field-of-view, and high temporal resolution places the EMCCD systems in a unique observational regime between traditional intensified video systems and wide-field survey instruments, enabling robust sampling of faint meteoroids while retaining precise kinematic information. To our knowledge the EMCCD survey is the faintest multi-station optical meteor survey yet undertaken; single-station systems reach fainter limits \citep{Ohsawa2019CMOS} but do not yield orbits.

A key result of this work is the mass-normalized velocity distribution. After correction, the EMCCD distribution agrees with the CMOR distribution of \citet{Moorhead2017} near 20 km s$^{-1}$ but exceeds it by a factor of about 1.4 at 30 km s$^{-1}$, 2 at 40--50 km s$^{-1}$ and 3 at 60--65 km s$^{-1}$. The HRMP distribution \citep{Taylor1995} lies above ours by up to a factor of 3 at 35--40 km s$^{-1}$ and below it by a similar factor at 60 km s$^{-1}$, while the Super-Schmidt distribution of \citet{Erickson1968} agrees with ours to within a factor of 1.5 over 25--45 km s$^{-1}$. Note that the bias corrections of Sections~\ref{sec:biases} and \ref{sec:synthetic} move the raw curve by only 10--20\% at any speed, so nearly all of the difference between the raw and debiased distributions is the $v^{-4.43}$ weighting used to form the mass-limited sample, and the high-speed excess relative to the radar distributions rests mainly on that exponent. The excess is also in the direction of the uncorrected time-of-day bias (Section~\ref{subsec:uncorrected}), which favours apex radiants. Until that bias is bounded we do not read the excess as evidence that existing models of the sporadic complex omit a high-speed source.

The fitted power-law velocity exponent of -4.43 $\pm$ 0.20 (where the uncertainty comes from the \citet{JacchiaVernianiBriggs1967} least square fit coefficient errors) provides a useful empirical description of the intermediate-to-high velocity regime, but the systematic excess observed below $\approx 20\,\mathrm{km\,s^{-1}}$ points to additional structure. We note that this is similar to previously estimated empirical and theoretical velocity power-law exponents, including $-4.6\pm0.6$ from \citet{Taylor1995}, and values from \citet{Erickson1968}, used to transform magnitude-limited samples to mass-limited samples. This low-velocity enhancement may reflect a combination of residual detection biases and a genuine contribution from low-inclination, asteroidal meteoroid populations. The overall non-monotonic shape of the distribution therefore supports a multi-component origin for the sporadic background, rather than a single continuous population.

The debiased meteoroid flux derived from this dataset is broadly consistent with canonical interplanetary dust models, including the Gr{\"u}n flux curve and subsequent engineering environment models. The observed power-law behaviour across several orders of magnitude in mass reinforces the expectation of a collisional cascade governing the meteoroid population. At the same time, deviations at the lowest masses highlight the continued importance of uncertainties in luminous efficiency and mass calibration, while scatter at the highest masses reflects the intrinsically low event statistics in this regime. Despite these limitations, the agreement in both slope and normalization provides an important independent optical validation of widely used meteoroid environment models.

One of the principal strengths of this dataset is its multi-year temporal baseline, which effectively averages over seasonal variations and short-term enhancements in meteor activity. As a result, the derived fluxes and velocity distributions represent a robust estimate of the time-averaged sporadic meteoroid environment at Earth orbit. This distinguishes the present work from shorter-duration optical surveys and enables more direct comparison with radar and in-situ dust measurements.

\subsection{The 85 mm lens upgrade}
\label{subsec:lensupgrade}
\begin{figure}
    \centering
    \includegraphics[width=\textwidth]{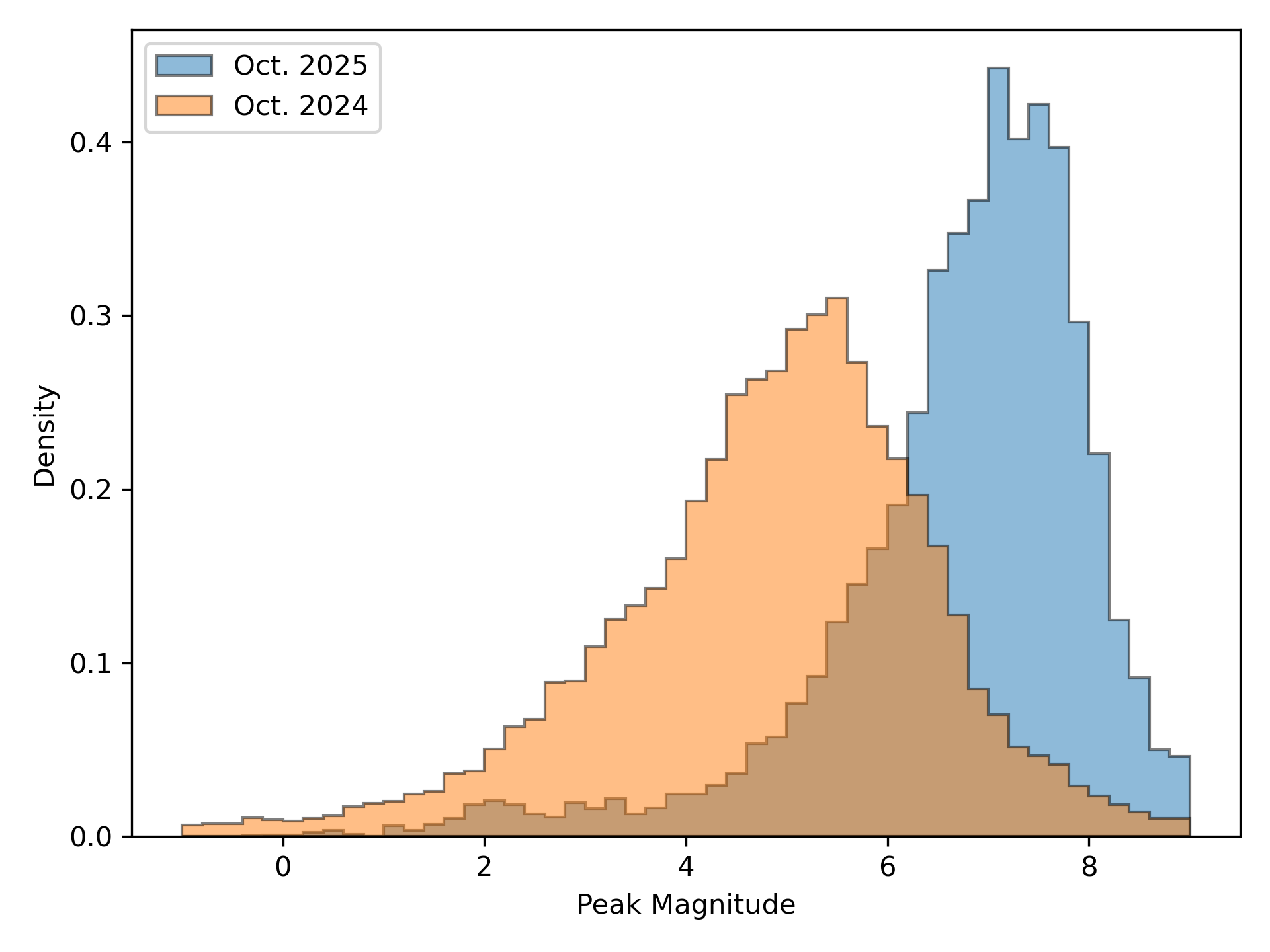}
    \caption{Frequency distributions of EMCCD peak magnitude data from October 2024 and 2025 shows a roughly 2 magnitude increase after switching from 50 mm, f/1.2 to 85 mm, f/1.2 lenses.}
    \label{fig:EMCCD_NewLensPeakMagnitudes}
\end{figure}

In late June 2025 the 50 mm f/1.2 Nikkor lenses on the four CAMO EMCCD cameras were replaced with 85 mm f/1.2 Rokinon lenses. The new lenses reduce the field of view from 14.7\textdegree\ to 9.0\textdegree\ on a side but allow fainter meteors to be detected. Before the change we predicted a gain of 1.5--2 magnitudes in the stellar limiting magnitude; the measured stellar limit in the new configuration is +12 for point sources at a signal-to-noise ratio of 5 (Table~\ref{tab:EMCCDspecs}). The meteor peak-magnitude distribution for the first three months of operation (approximately 16,000 two-station detections) is shifted about 2 magnitudes fainter than that of the same month a year earlier (Figure~\ref{fig:EMCCD_NewLensPeakMagnitudes}); we note that this shift is a property of the detected sample, not a limiting-magnitude measurement, and that the two Octobers differ in weather and lunar coverage, so we read it as consistent with the predicted gain rather than as confirming it. The fainter limit will allow smaller meteoroids, and those with lower entry speeds, to be characterized. In addition to the lens change, the F-camera pair was re-pointed to sample a volume overlapping the CMOR radar transmitter radiation pattern, which is intended to increase the yield of simultaneous radar--optical detections for future comparison.

\subsection{Limitations and further work}
\label{subsec:limitations}
Despite these advances, several limitations remain. The detection-efficiency corrections are based on synthetic meteor modelling, which in turn rests on assumed orbital and physical-property distributions. Systematic errors in those assumptions propagate directly into the debiased results. The applied corrections are, however, small: they move the raw velocity distribution by 10--20\% at all speeds, whereas the transformation to a mass-limited sample (Section~\ref{subsec:debiasedvel}) changes it by more than two orders of magnitude at 60 km s$^{-1}$, so the shape of the debiased distribution above 30 km s$^{-1}$ is set mainly by the adopted velocity exponent and its $\pm 0.20$ uncertainty rather than by any other major uncertainty in the observations. Uncertainties in the mass--magnitude relationship (the luminous efficiency) remain the dominant error in converting brightness to mass, particularly at the faint end, and enter the flux normalization directly. Two of the twelve biases in Table~\ref{tab:BiasSummary} are not corrected in any way in our survey: the spectral response bias, which cannot be corrected without knowledge of individual meteor spectra, and the time-of-day bias, which favours apex (high-speed) radiants and therefore acts in the same direction as the high-speed enhancement of Section~\ref{subsec:discussflux}. The 2.0 pixel/frame motion cutoff (Section~\ref{subsec:instrumentalbiases}) removes slow meteors within about 15\textdegree\ of their radiant and so acts against the low-speed excess, which is therefore, if anything, underestimated. In addition, the magnitude-dependent detection efficiency of Table~\ref{tab:PeakMags}, the radiant-elevation efficiency of Section~\ref{sec:synthetic} and the radiant-exclusion factor of Section~\ref{subsec:geometricbiases} are characterized but not applied (Section~\ref{subsec:application}), so the debiased distributions are corrected for the geometry of the collecting volume but not for the loss of the faintest meteors or of radiants near the camera line of sight.

Further work will focus on refining system calibrations, expanding the dataset with the upgraded optical configuration, and exploiting the radar and spectral system overlaps for multi-instrument validation. In particular, combining EMCCD observations with radar and spectroscopy and potentially in-situ measurements offers a promising path toward a more unified and physically consistent description of the near-Earth meteoroid environment.

\section{Conclusions}
\label{sec:conclusions}
We have described the CAMO EMCCD cameras, enumerated the observational biases that act on a faint two-station optical meteor survey, measured the detection efficiency of the pipeline directly by injecting synthetic meteors into real imagery, and applied the collecting-area and areal detection-efficiency corrections to the 151,355 two-station meteors observed before 2025 to obtain a mass-limited velocity distribution and a sporadic flux. The principal conclusions are as follows.

\begin{enumerate}
\item Four EMCCD cameras with 50 mm f/1.2 optics, operating at 32.7 frames s$^{-1}$ over 14.7\textdegree\ fields since 2016, reach a stellar limit of +10.5 and a meteor peak-magnitude limit of about +8, with individual track segments detected to +10 (Section~\ref{subsec:limitingmag}). More than 1.6 million meteors have been recorded and 194,370 two-station orbits computed, making this to our knowledge the faintest multi-station optical meteor survey yet undertaken.
\item The 2-magnitude gap between the stellar and meteor peak limits is shown to be a property of the detection process, not of the sensor. A meteor peaking near +8 must pass the three-frame minimum on its faintest segments alone, whereas a brighter meteor meets it by carrying its +9 to +10 end segments as extensions of a track already established (Section~\ref{sec:synthetic}). This empirical gap cannot be inferred from the hardware specification alone and is an explicit measured quantity derived from our de-biasing analysis.
\item Injection--recovery tests give a pipeline detection efficiency of 96\% at peak magnitude +5, 83\% at +6, 34\% at +7 and 21\% at +8 to +9 (Table~\ref{tab:PeakMags}), with the recovered magnitudes biased bright by 0.3--0.6 mag at +6 to +7. Realistic trajectory simulations of more than a million synthetic meteors reproduce these fractions and show near-complete recovery for radiants above 30\textdegree\ elevation (Figure~\ref{fig:SimulatedAvVelAltAz}).
\item Of twelve biases identified (Table~\ref{tab:BiasSummary}), the largest geometric bias is the exclusion of radiants near the camera line of sight: a minimum offset of 25\textdegree--37\textdegree\ for 11 km s$^{-1}$ meteors against 4\textdegree--6\textdegree\ at 72 km s$^{-1}$, or 9--20\% against 0.2--0.6\% of the visible hemisphere (Section~\ref{subsec:geometricbiases}). It is characterized here but not yet applied as a correction (Section~\ref{subsec:application}). The spectral-response and time-of-day biases were identified as being potentially important but insufficient information is present per event to produce a specific correction. 
\item The de-biased cumulative mass distribution over $10^{-6}$--$10^{-3}$ kg has a measured mass index that steepens from $s \approx 1.95$--$2.32$ with increasing mass (Figure~\ref{fig:CumulativeMassDist}). After correction and transformation to a mass-limited sample with a velocity exponent of $-4.43 \pm 0.20$, the velocity distribution at high speeds exceeds the CMOR \citep{Moorhead2017} and HRMP \citep{Taylor1995} distributions by a factor of 2--3 above 40 km s$^{-1}$ and agrees with the Super-Schmidt distribution of \citet{Erickson1968} to within 1.5$\times$ over 25--45 km s$^{-1}$ (Figure~\ref{fig:MassNormalizedVelocityDistribution}). The applied bias corrections themselves change the raw distribution by only 10--20\%; the uncertainty of the mass-limited distribution is instead dominated by the adopted velocity exponent, which depends on the product of the mass index and the velocity exponent of the luminous efficiency.
\item The debiased sporadic flux agrees with the \citet{Grun1985} interplanetary flux model to better than a factor of 2 at $10^{-6}$ and $10^{-4}$ kg, and its slope brackets the Gr\"un value in the same interval (Figure~\ref{fig:MeteoroidFluxSporadics}) -- an independent optical confirmation of that model in a mass range where it had previously rested on interpolation \citep{Drolshagen2017Accumulation}.
\item The June 2025 upgrade to 85 mm f/1.2 lenses has raised the stellar limit to +12 at a signal-to-noise ratio of 5 and shifted the detected peak-magnitude distribution about 2 magnitudes fainter (Section~\ref{subsec:lensupgrade}); the survey continues in this configuration.
\end{enumerate}

The dominant remaining uncertainties are the luminous efficiency, which enters both the mass scale and the flux normalization, and the adopted velocity exponent, which sets the shape of the mass-limited distribution above 30 km s$^{-1}$ (Section~\ref{subsec:limitations}).

\section*{Data Availability}
The CAMO EMCCD two-station database (194,370 orbits, 2016--2026) is maintained by the Western Meteor Physics Group and is available from the corresponding author on reasonable request. The pre-2025 analysis set used for every distribution in Section~\ref{sec:results} (151,355 events: trajectory, orbit, peak magnitude and photometric mass for each) is likewise available from the corresponding author on reasonable request. The synthetic-meteor injection code and the DetectionApp configuration used for the detection-efficiency tests are available from the authors on request; the underlying software packages are listed with citations below. Gaia DR2 data are available from the ESA Gaia archive (\url{https://gea.esac.esa.int/archive/}).

\begin{acknowledgments}
This work was supported in part by the NASA Meteoroid Environment Office under cooperative agreement 80NSSC24M0060. PGB also acknowledges funding support from the Natural Sciences and Engineering Research council of Canada and the Canada Research Chairs program.

This work has made use of data from the European Space Agency (ESA) mission
{\it Gaia} (\url{https://www.cosmos.esa.int/gaia}), processed by the {\it Gaia}
Data Processing and Analysis Consortium (DPAC,
\url{https://www.cosmos.esa.int/web/gaia/dpac/consortium}). Funding for the DPAC
has been provided by national institutions, in particular the institutions
participating in the {\it Gaia} Multilateral Agreement.

The authors thanks Jason Gill and Zbigniew Krzmenski for software and hardware support and maintenance over the course of this survey. 
\end{acknowledgments}

\facilities{CAMO, CMOR, Gaia}

\software{DetectionApp \citep{Gural2022},
          METAL \citep{WerykBrown2012},
          RMS/SkyFit2 \citep{Vida2021-GMN},
          WesternMeteorPyLib \citep{Vida2020-MC1},
          MetSim \citep{WMPL},
          SExtractor \citep{Bertin1996},
          SCAMP \citep{Bertin2006},
          MILIG \citep{Borovicka1990}
          }

\bibliographystyle{aasjournal}
\bibliography{emccd_PASP}
\vfill
\newpage

\appendix

\section{Observational Bias Derivations}
\label{app:biasderivations}
This appendix gives the full derivations and supporting figures for the biases summarized in Table~\ref{tab:BiasSummary} and Section~\ref{sec:biases}.

\textbf{Software detection cutoffs.} The angular velocity of any object with respect to the camera is

\begin{linenomath*}
\begin{equation}
    \omega (^\circ /second) = \frac{180 V_{\infty}  \sin D}{\pi q}
\label{eq:AngularMotion}
\end{equation}
\end{linenomath*}

where $V_{\infty}$ is the meteor entry velocity, $D$ is the radiant angular distance, and $q$ is the range at the 45\textdegree\ pointing angle of the EMCCD cameras. Table \ref{tab:ObjectMotions} gives the resulting apparent motions for representative objects, from satellites ($<1.5$ pixels/frame) to the fastest Solar System meteors (27--38 pixels/frame), motivating the operational cutoffs of 2.0 and 150 pixels/frame adopted in Section~\ref{subsec:instrumentalbiases}.

\begin{table}
    \centering
    \caption{Apparent motion of moving objects across the EMCCD image plane.}
    \label{tab:ObjectMotions}
    \begin{tabular}{l c c c c c}
         & Speed & Radiant & Range & $\omega$ & pixels per frame \\
         & (km/s) & Angle ($^\circ$) & (km) & ($^\circ$ /s) & \\
         \hline
         ISS & 7.7 & 45 & 565 & 0.6 & 0.6 \\
         Low-Earth Orbit & 7.8 & 45 & 225 & 1.4 & 1.5 \\
         Slow Meteor & 11 & 15 & 100-135 & 1.2-1.6 & 1.3-1.8 \\
         Fast Meteor & 72 & 90 & 120-170 & 24-34 & 27-38 \\
         \hline
    \end{tabular}
\end{table}

\textbf{Overlap area.} The effective collecting volume for each camera is approximated as a square frustum between the maximum begin height and minimum end height,

\begin{linenomath*}
\begin{equation}
    Volume = \frac{1}{3} h_{obl} \big( A_1 + A_2 + \sqrt{A_1 A_2}\big)
\end{equation}
\end{linenomath*}

where $h_{obl}$ is the oblique height given by

\begin{equation}
    h_{obl}=\frac{h_{max}-h_{min}}{\cos(\theta)}
\end{equation}

and $A_1$, $A_2$ are the bottom and top areas given by

\begin{equation}
    A_{1,2} = 4h_{1,2}^2\tan^2\bigg(\frac{\theta_{\mathrm{FOV}}}{2}\bigg),
\end{equation}

where $\theta_{\mathrm{FOV}}$ is the full field-of-view angle (14.7\textdegree) and $\theta$ in $h_{obl}$ is the pointing zenith angle of Table~\ref{tab:EMCCDspecs}.

\begin{figure}
    \centering
    \includegraphics[width=\textwidth]{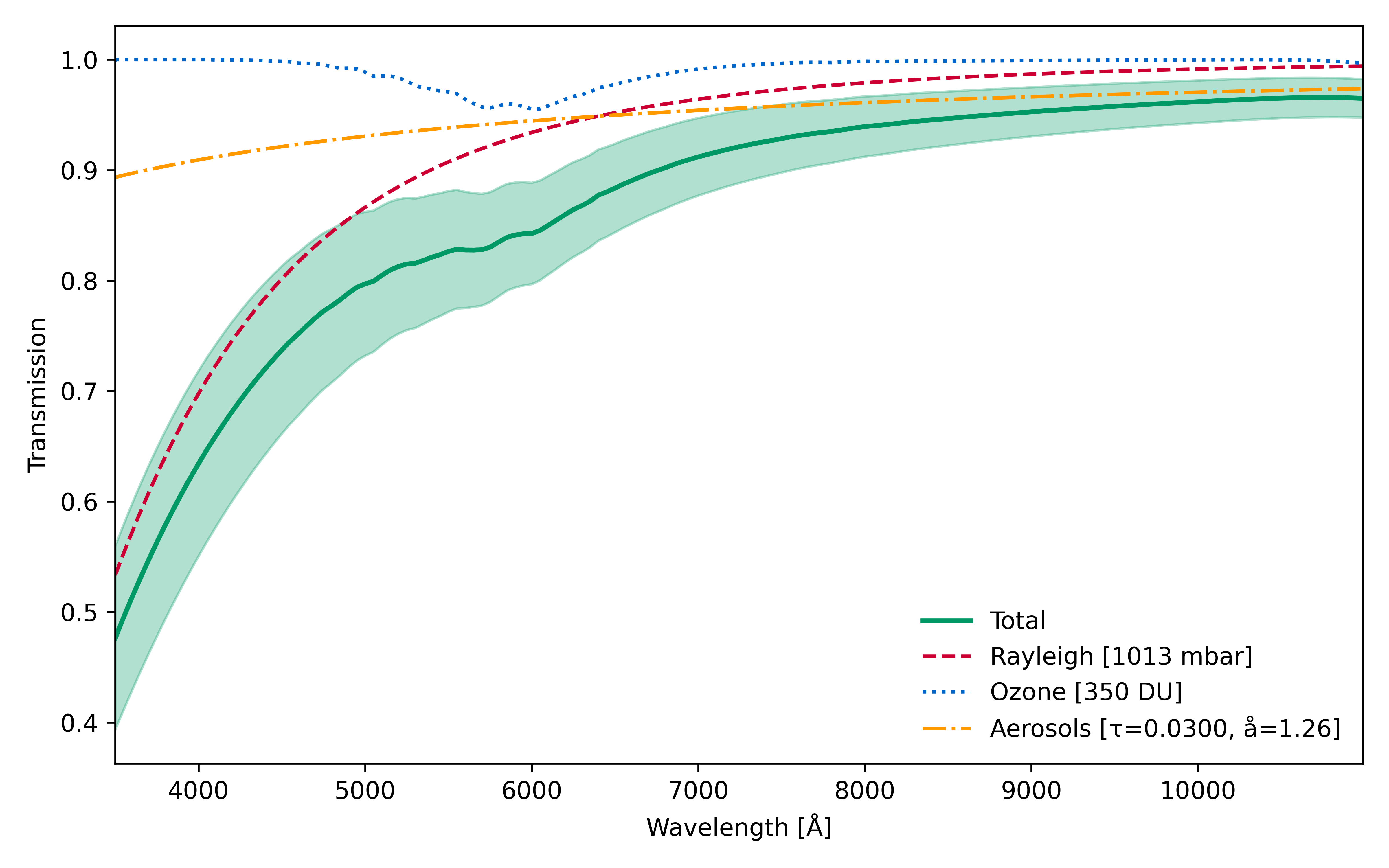}
    \caption{Estimated transmission vs wavelength at the Elginfield and Tavistock sites using yearly averaged values for pressure (1013 $\pm$ 2 mbar), ozone (350 $\pm$ 25 DU), aerosol optical depth ($\tau = 0.03 \pm 0.02$), and the Angstr{\"o}m exponent describing how aerosol extinction changes with wavelength. The solid curve represents the total expected transmission with the uncertainty shown by the shaded fill area.}
    \label{fig:ElginfieldExtinction}
\end{figure}

\textbf{Atmospheric extinction.} For small zenith angles ($\theta \lesssim 60^{\circ}$), the airmass $Z$ is given by $Z=\sec(\theta)$, allowing extinction to be calculated at each range cell from its zenith angle and normalized back to the zenith (where $Z=1$), independently of the range normalization to 100 km described in Section~\ref{subsec:geometricbiases}. Figure \ref{fig:ElginfieldExtinction} gives the resulting modelled transmission at both sites.

\begin{figure}
    \centering
    \includegraphics[width=\textwidth]{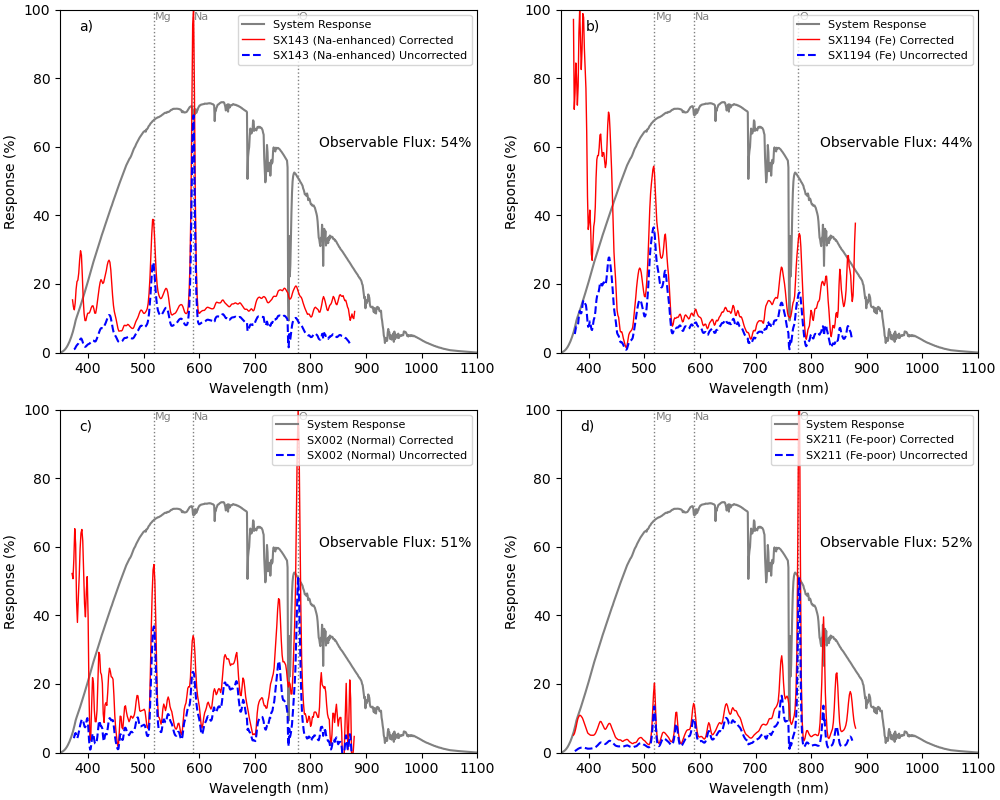}
    \caption{The expected EMCCD response for four spectrally different meteors - this shows how meteoroid composition can affect observability. The solid 'corrected' curves are from Voj{\'a}{\v{c}}ek et al.'s "Catalogue of representative meteor spectra" \citep{Vojacek2015} while the dashed 'uncorrected' curves represent the EMCCD response given our system characteristics. Observable flux refers to the percentage of the total meteor flux that can be observed given our atmospheric and system response.}
    \label{fig:MeteorSpectralResponse}
\end{figure}

\begin{figure}
    \centering
    \includegraphics[width=\textwidth]{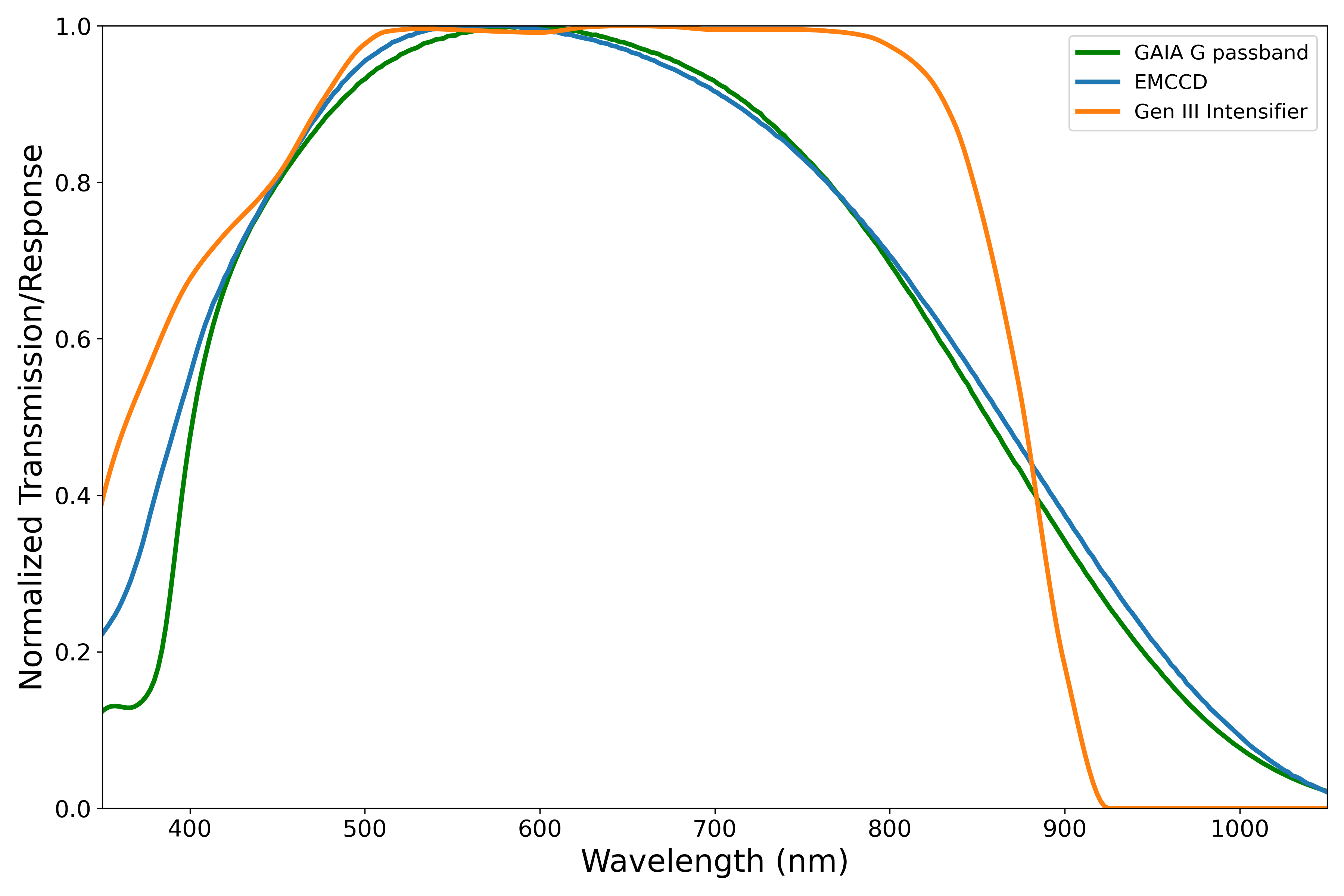}
    \caption{Normalized spectral response curves for the EMCCD camera system (blue), Gaia g-band passband (green), and Gen-III image intensifier (orange) as a function of wavelength (350--1050 nm). The EMCCD and Gaia G-band responses are closely matched, rising steeply from ~380 nm to a broad plateau near unity between ~500--850 nm before tapering to a cutoff near 950 nm. The Gen III intensifier shares a similar overall bandwidth but exhibits higher blue-end sensitivity and a sharper long-wavelength cutoff at ~950 nm.}
    \label{fig:NormalizedEMCCDIntensifierResponse}
\end{figure}

\textbf{Spectral response.} Figure \ref{fig:MeteorSpectralResponse} shows the expected EMCCD response for four spectrally distinct meteor types, and Figure \ref{fig:NormalizedEMCCDIntensifierResponse} compares the normalized system response against the Gaia G passband and a Gen-III image intensifier. Together they give the basis for the spectral bias discussed in Section~\ref{subsec:uncorrected} and for the spectral comparison with the other CAMO systems in Section~\ref{subsec:systemcomparison}.

\begin{figure}
    \centering
\includegraphics[width=0.9\textwidth]{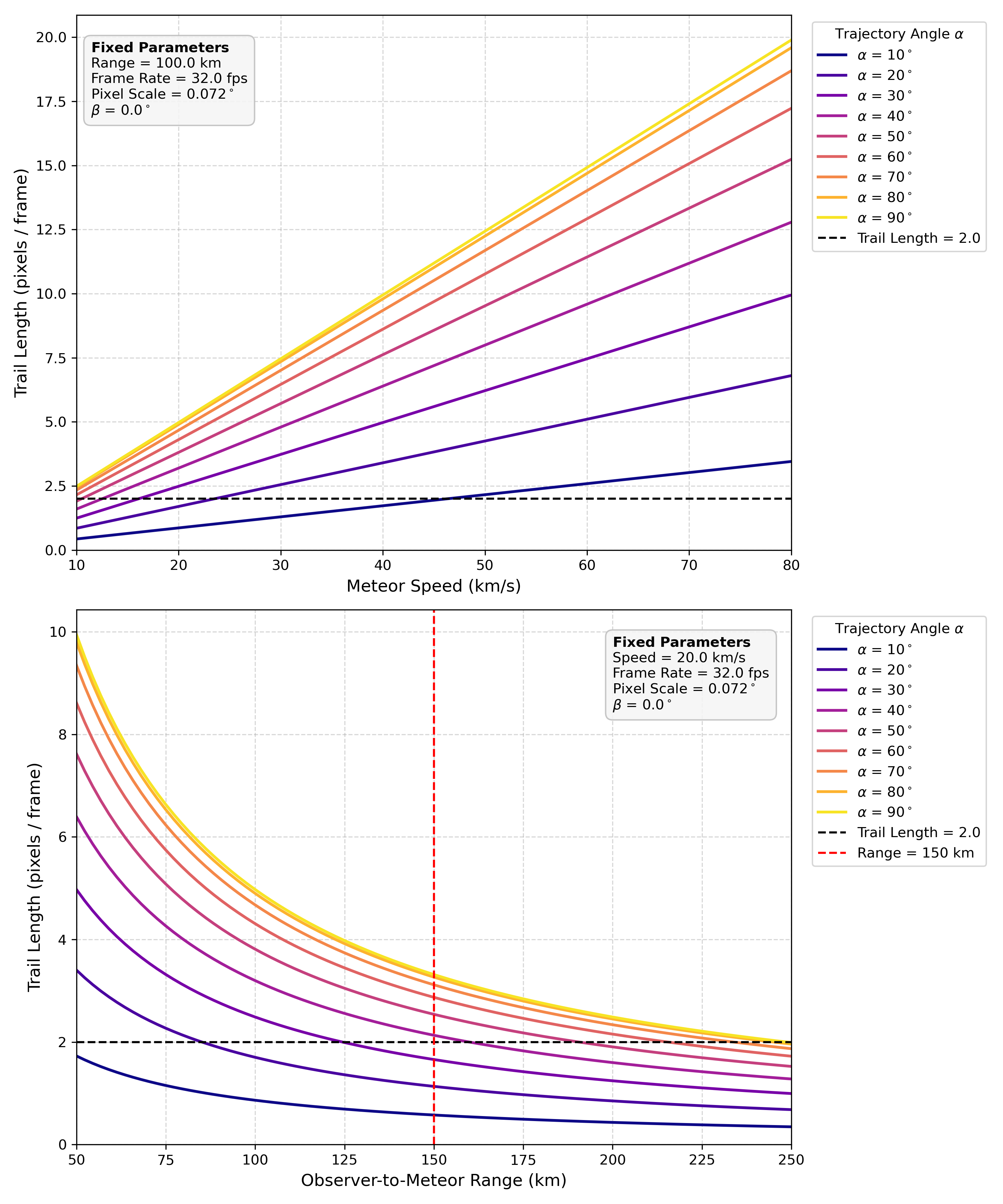}
    \caption{When the look angle between the observer and the meteor trajectory is varied, meteor trajectories close to line of sight ($\psi$ \textless 10 \textdegree) are difficult to detect. Similarly, increasing range reduces the detectability with decreasing $\psi$. The dashed line at 2 pixels per frame shows the minimum acceptable frame-to frame motion required for reliable detection with the EMCCD DetectionApp software. The red vertical line at 150 km indicates the approximate maximum range of meteors that are observed with the described pointings.}
    \label{fig:TrailLengthVsSpeed}
\end{figure}

\begin{figure}
    \centering
    \includegraphics[width=0.9\textwidth]{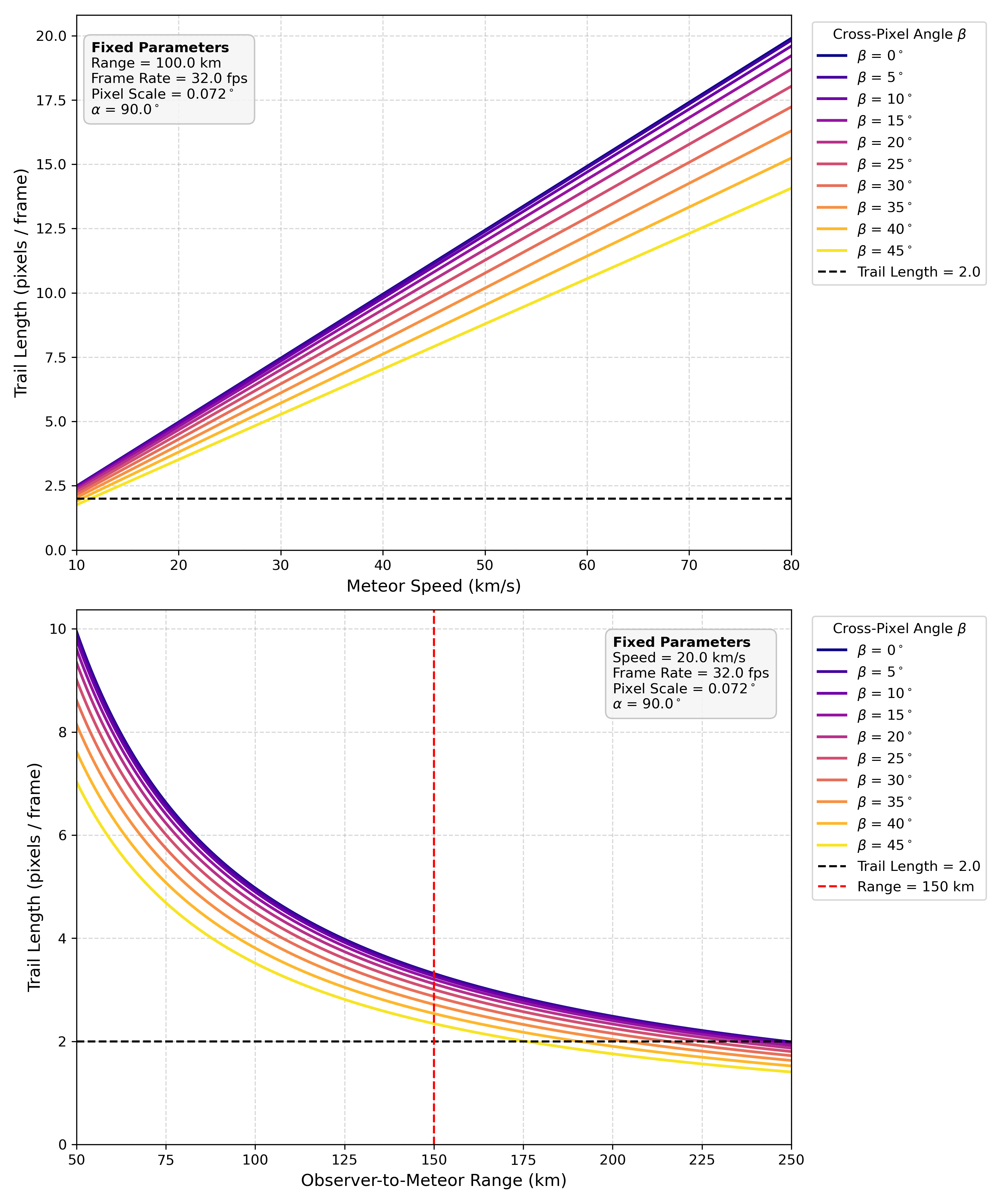}
    \caption{A change in the track angle of the meteor trajectory on the sensor changes the effective trail length when measured in pixels per frame. As $\chi$ increases, meteors at distant ranges become more difficult to detect with a 2 pixel per frame limit (dashed line). The red vertical line at 150 km indicates the approximate maximum range of meteors that are observed with the described pointings.}
    \label{fig:TrailLengthByBeta}
\end{figure}

\textbf{Trail length and dwell time.} For the small angle subtended by a pixel on the sky, the trail length in pixels per frame for a meteor moving orthogonal to the camera line-of-sight is approximated as

\begin{equation}
    Trail Length = \frac{v}{Rf\tan(p)}
\label{eq:TrailLengthSimple}
\end{equation}

where $v$ is the meteor speed (km\,s$^{-1}$), $R$ is the range to the meteor (km), $f$ is the frame rate (Hz), and $p$ is the pixel scale in radians. Since meteors rarely traverse the detector aligned with its rows or columns, the more general expression is

\begin{equation}
    Trail Length = \frac{v\sin(\psi)\cos(\chi)}{Rf\tan(p)}
\label{eq:TrailLengthExtended}
\end{equation}

where $\psi$ is the angle between the camera look direction and the meteor trajectory, and $\chi$ (0--45\textdegree) is the angle between the meteor path and the detector row/column direction. Figure \ref{fig:TrailLengthVsSpeed} shows the effect of $\psi$ at a range of 100 km: at $\psi=90^\circ$ all realistic-speed meteors are detectable above our 2-pixel/frame threshold, but as $\psi$ decreases toward the line-of-sight, slow meteors fall below threshold first, with fast meteors remaining detectable to within a few degrees of the line-of-sight. Figure \ref{fig:TrailLengthByBeta} shows the corresponding effect of $\chi$: at 100 km range all meteors remain detectable regardless of speed, but beyond about 400 km, meteors with $\chi>25^\circ$ may fall below the 2-pixel/frame threshold.


\begin{figure}
    \centering
    \includegraphics[width=0.9\textwidth]{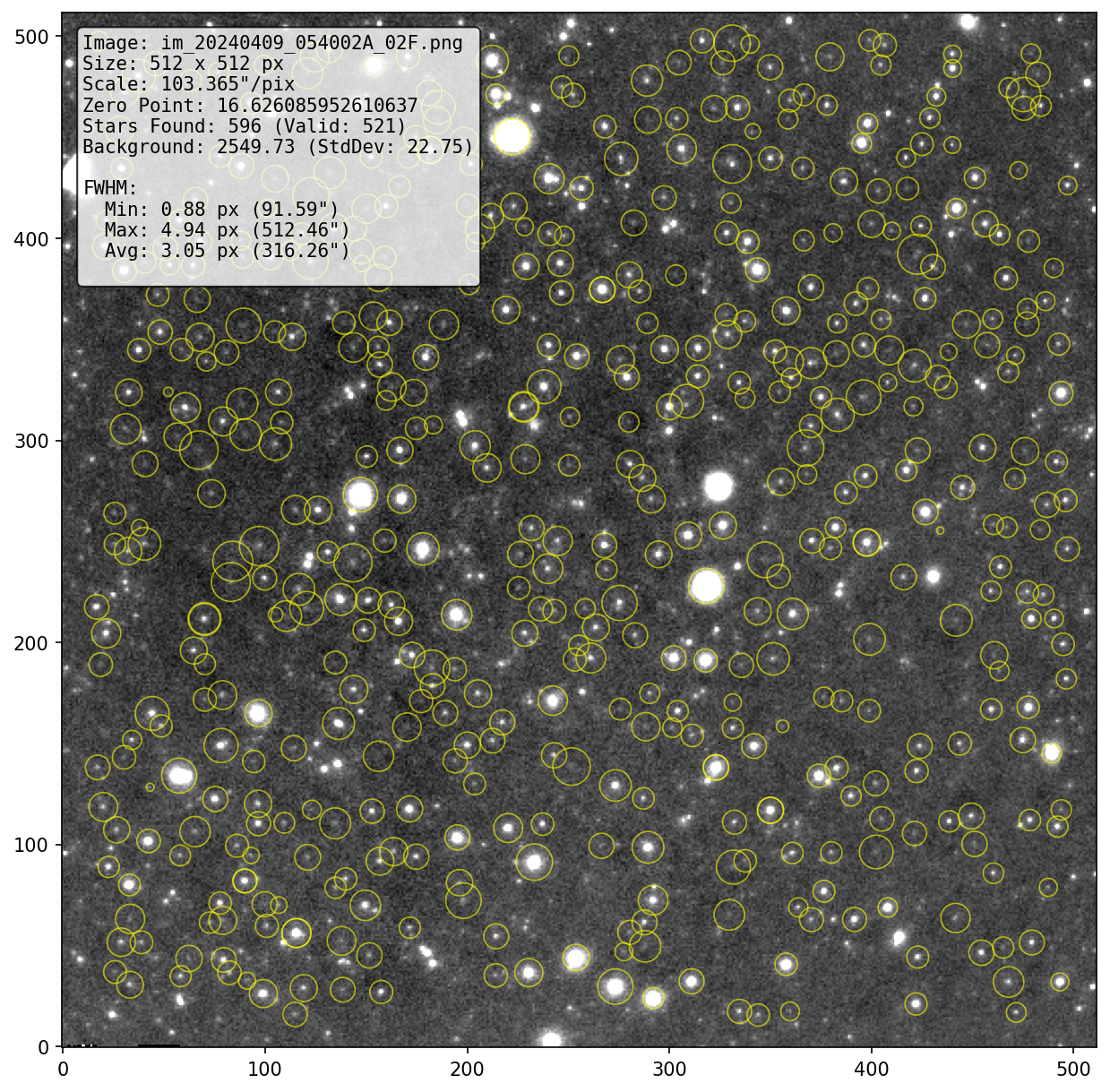}
    \caption{EMCCD 02F star detection results (yellow circles) with a measure of the size of the PSFs and plate scale. The average FWHM of the extracted PSFs is 3.05 pixels with a plate scale of 103.4"/pixel.}
    \label{fig:EMCCD_PSF_Extraction}
\end{figure}

Equations~\ref{eq:TrailLengthSimple} and \ref{eq:TrailLengthExtended} assume the meteor signal falls instantaneously on a single pixel; in practice the PSF FWHM is about 3 pixels (Figure \ref{fig:EMCCD_PSF_Extraction}), so flux sharing between adjacent pixels increases the actual trail length beyond the idealized prediction.

\textbf{Radiant position.} The minimum radiant offset angle required for detection is

\begin{equation}
    \gamma = \arcsin \left(\frac{R f\tan(np)}{v}\right)
\end{equation}

where $\gamma$ is the minimum radiant offset angle, $R$ is the range to the meteor, $f$ is the frame rate, $n$ is the minimum frame-to-frame shift in pixels (1.3, adopted to limit false detections), $p$ is the pixel scale in radians, as above, and $v$ is the meteor speed. 

\begin{figure}
    \centering
    \includegraphics[width=0.9\textwidth]{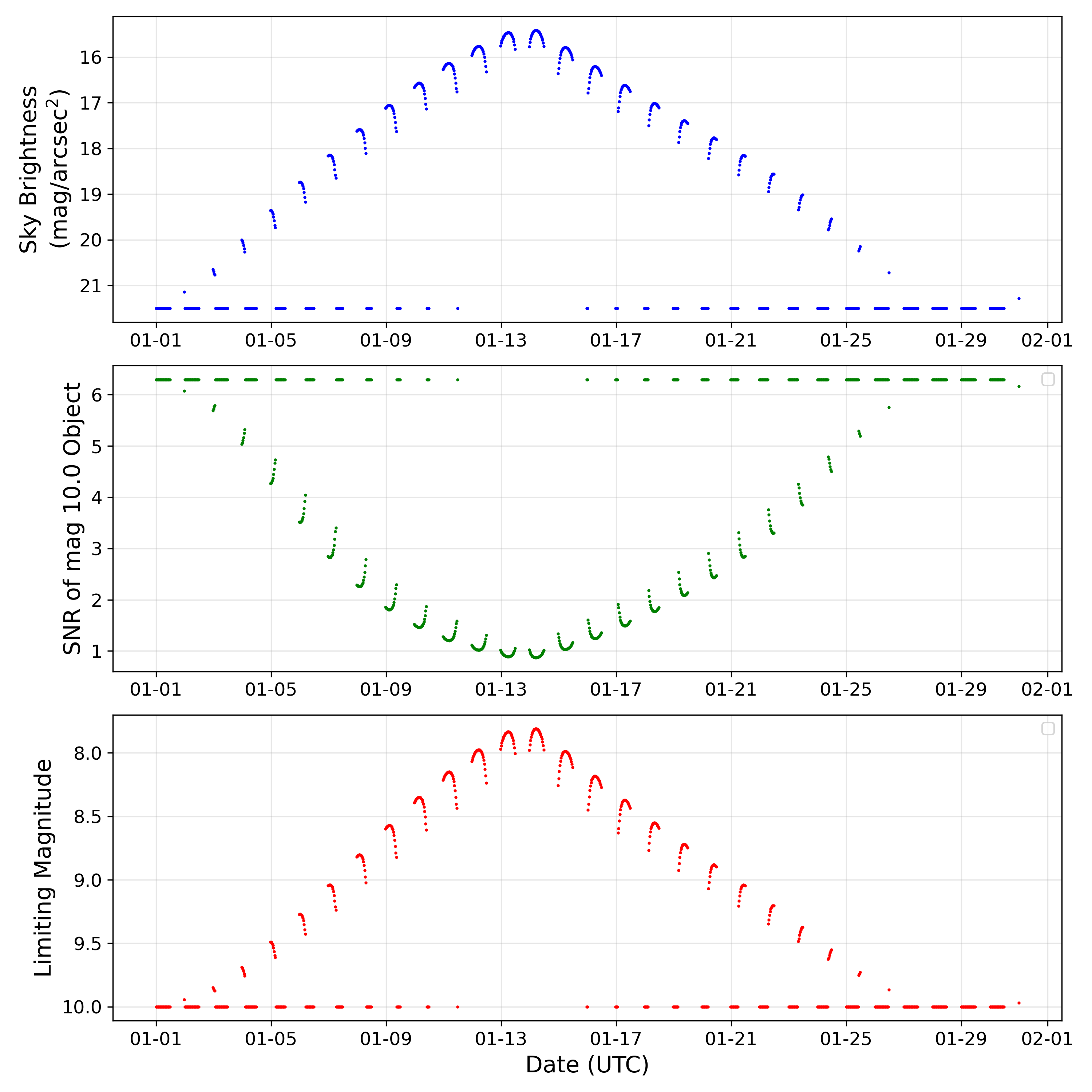}
    \caption{The lunar phase affects the limiting magnitude due to an increase in sky brightness as the lunar phase changes throughout a lunar month computed from our analytic model. For the month of January, 2025, these three figures show the expected change in sky brightness (upper), SNR of a 10th magnitude star, and limiting stellar magnitude. }
    \label{fig:LunarDetectability}
\end{figure}

\textbf{Lunar phase.} Figure \ref{fig:LunarDetectability} shows the modelled effect of lunar phase on sky brightness, SNR, and limiting magnitude for the Elginfield G camera pointing (azimuth = 0\textdegree, elevation = 48\textdegree) over the month of January 2025.

\section{Synthetic Meteor Pipeline: Implementation Details}
\label{app:synthetic}
This appendix gives implementation detail and supporting diagnostic figures for the synthetic meteor pipeline described in Section~\ref{sec:synthetic}.

\begin{figure}
    \centering
    \includegraphics[width=0.9\textwidth]{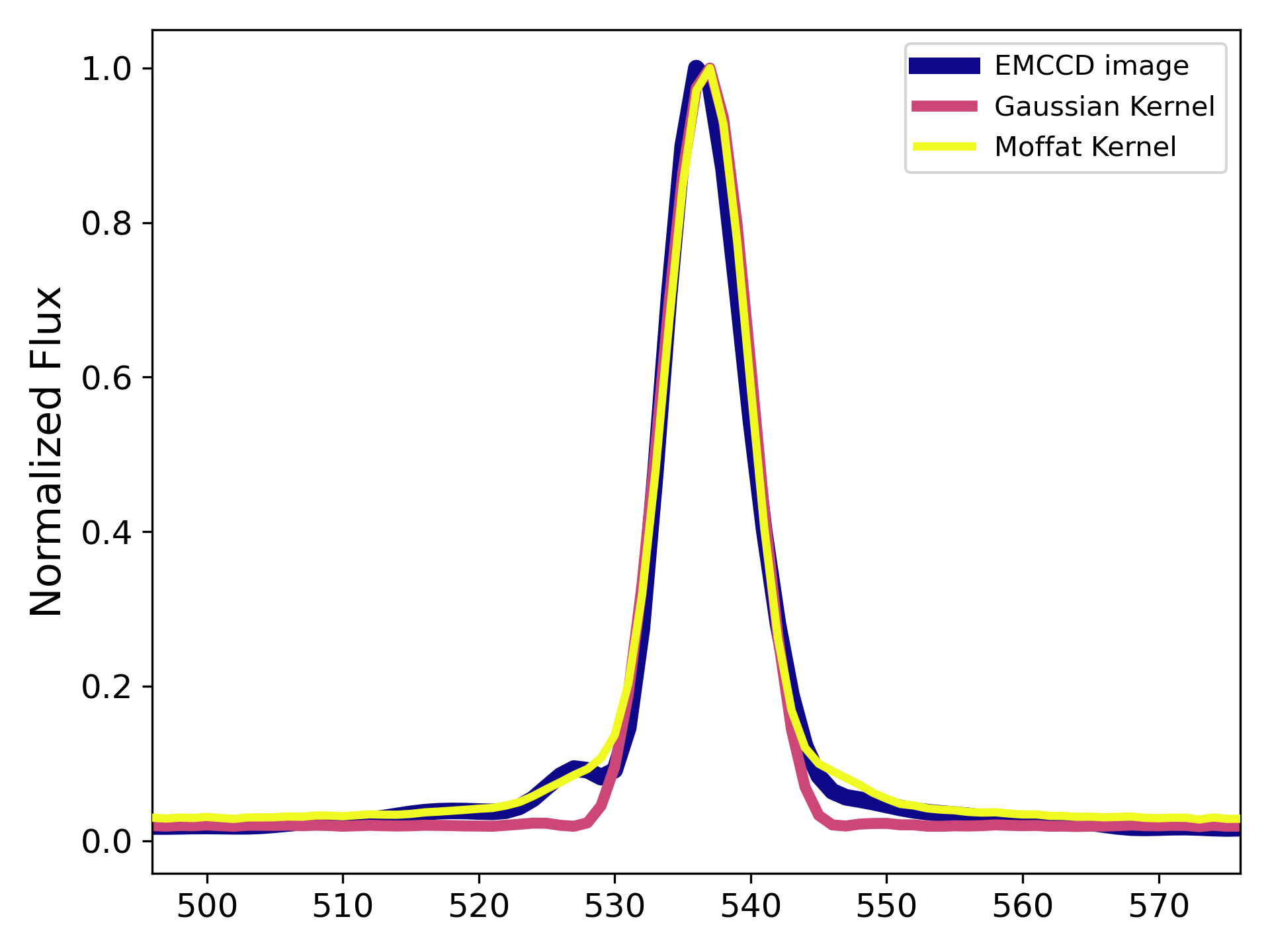}
    \caption{Gaussian and Moffat fits are compared to a real PSF extracted from an EMCCD image. To achieve a smooth fit, an 8x interpolation factor has been applied. Note that the Moffat kernel better captures the wings of the EMCCD stellar PSF. Here the x axis is pixel number across the image cutting through the centre of the PSF.}
    \label{fig:PSFFitInterpolated}
\end{figure}

\begin{figure}
    \centering
    \includegraphics[width=0.9\textwidth]{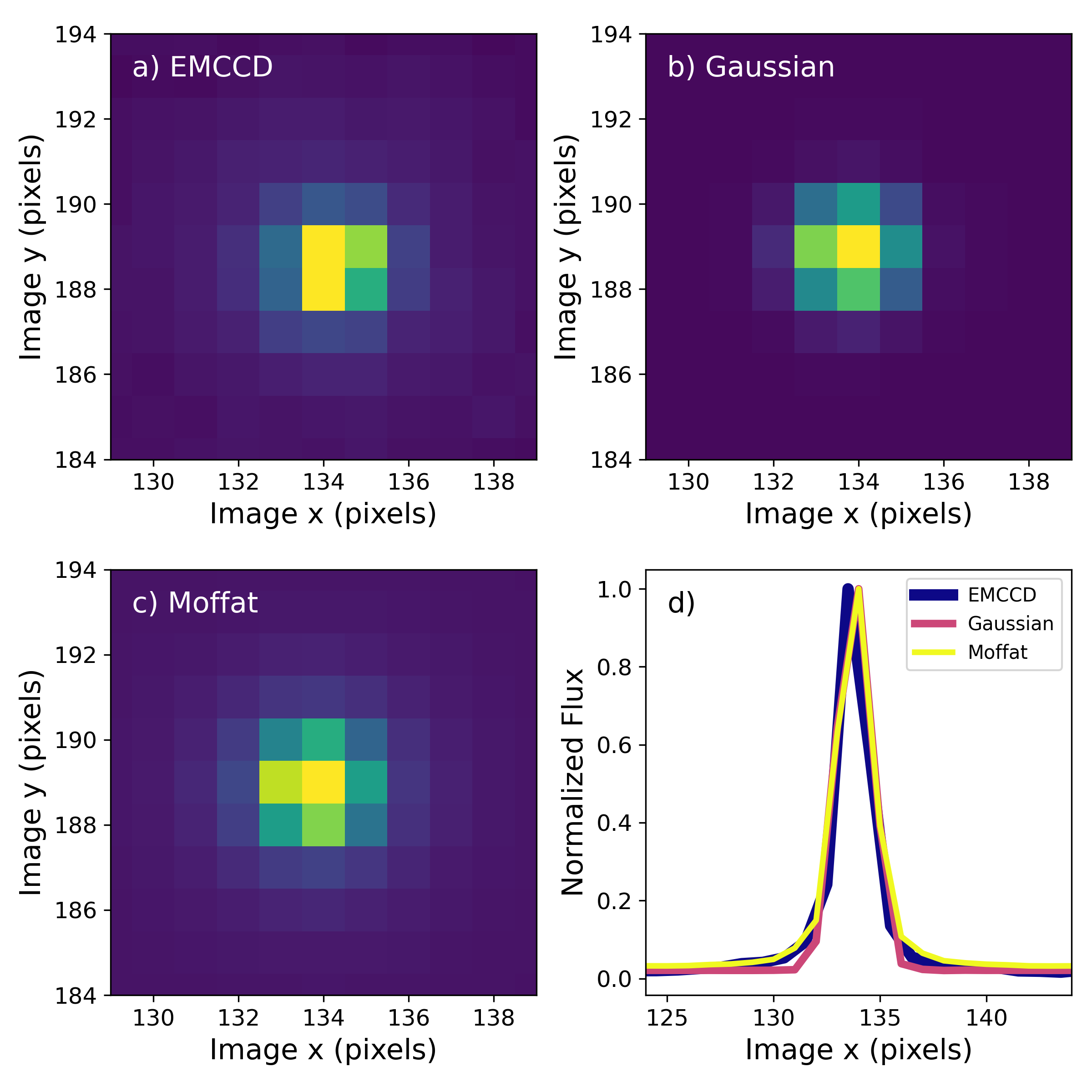}
    \caption{A comparison between a real star image (a), and both Gaussian (b) and Moffat (c) synthetic models shows the Moffat kernel as the best fit to our data.}
    \label{fig:StarFit1x}
\end{figure}

\begin{figure}
    \centering
    \includegraphics[width=0.9\textwidth]{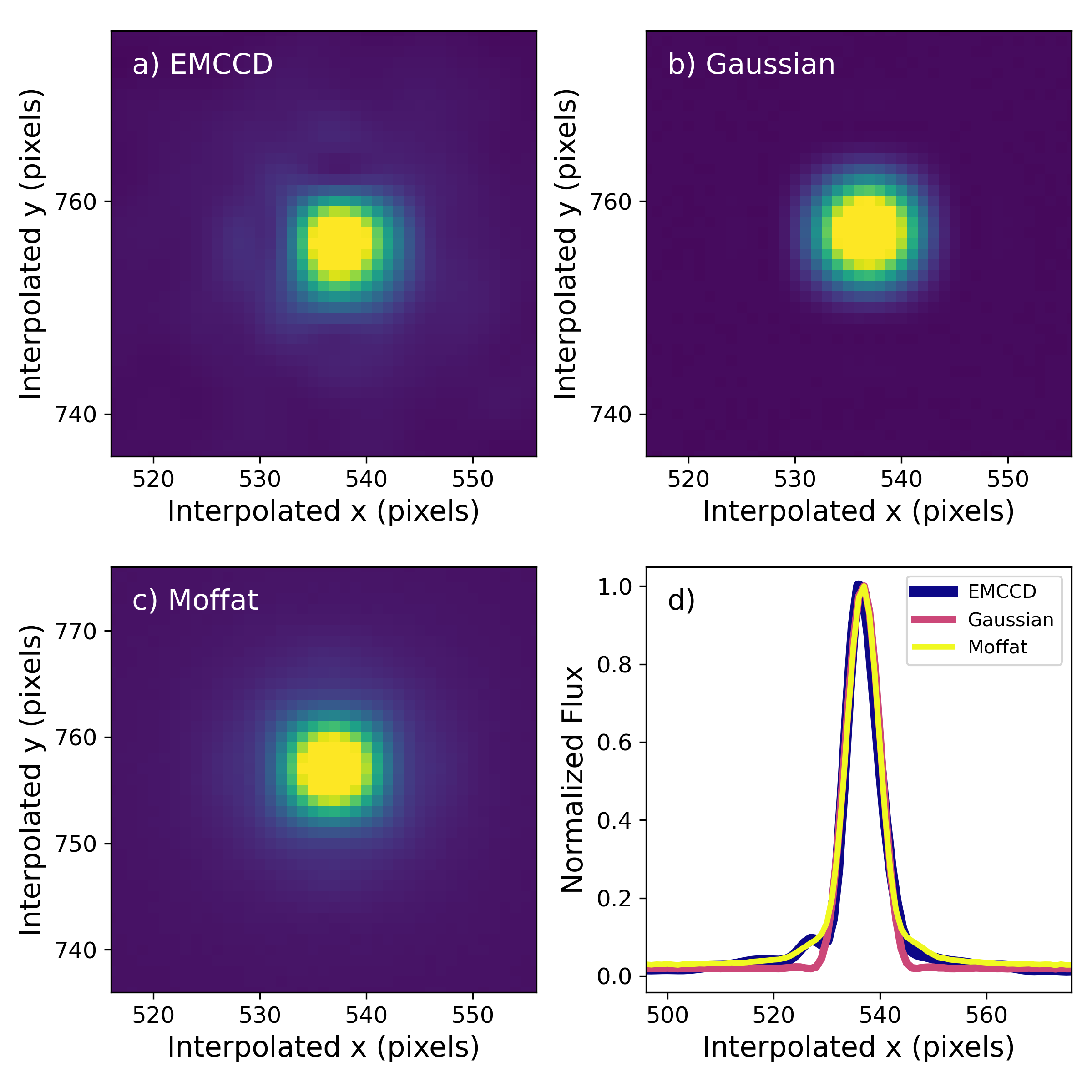}
    \caption{Interpolating Figure \ref{fig:StarFit1x} by 4x helps highlight the differences between the different kernels applied to create the synthetic star fields.}
    \label{fig:StarFit4x}
\end{figure}

\textbf{PSF kernel selection.} After scaling (Eq.~\ref{eq:fluxscalar}), synthetic meteor segments are individually rotated and added to the star-field array, after which a kernel is convolved with the image to simulate the observed stellar PSF. A Gaussian kernel underestimates the energy in the PSF wings compared to real EMCCD imagery (Figures \ref{fig:PSFFitInterpolated}--\ref{fig:StarFit4x}); this is expected, since the under-sampled images combined with the non-Gaussian, spherically-aberrated wings of the f/1.2 optics are better represented by a Moffat kernel. Background noise is then added, the image is rebinned, and a 'twinkle' factor simulates seeing before the frame is written to the internal VID format used throughout the WMPG pipeline for ingestion into DetectionApp.

\begin{figure}
    \centering
    \includegraphics[width=0.75\textwidth]{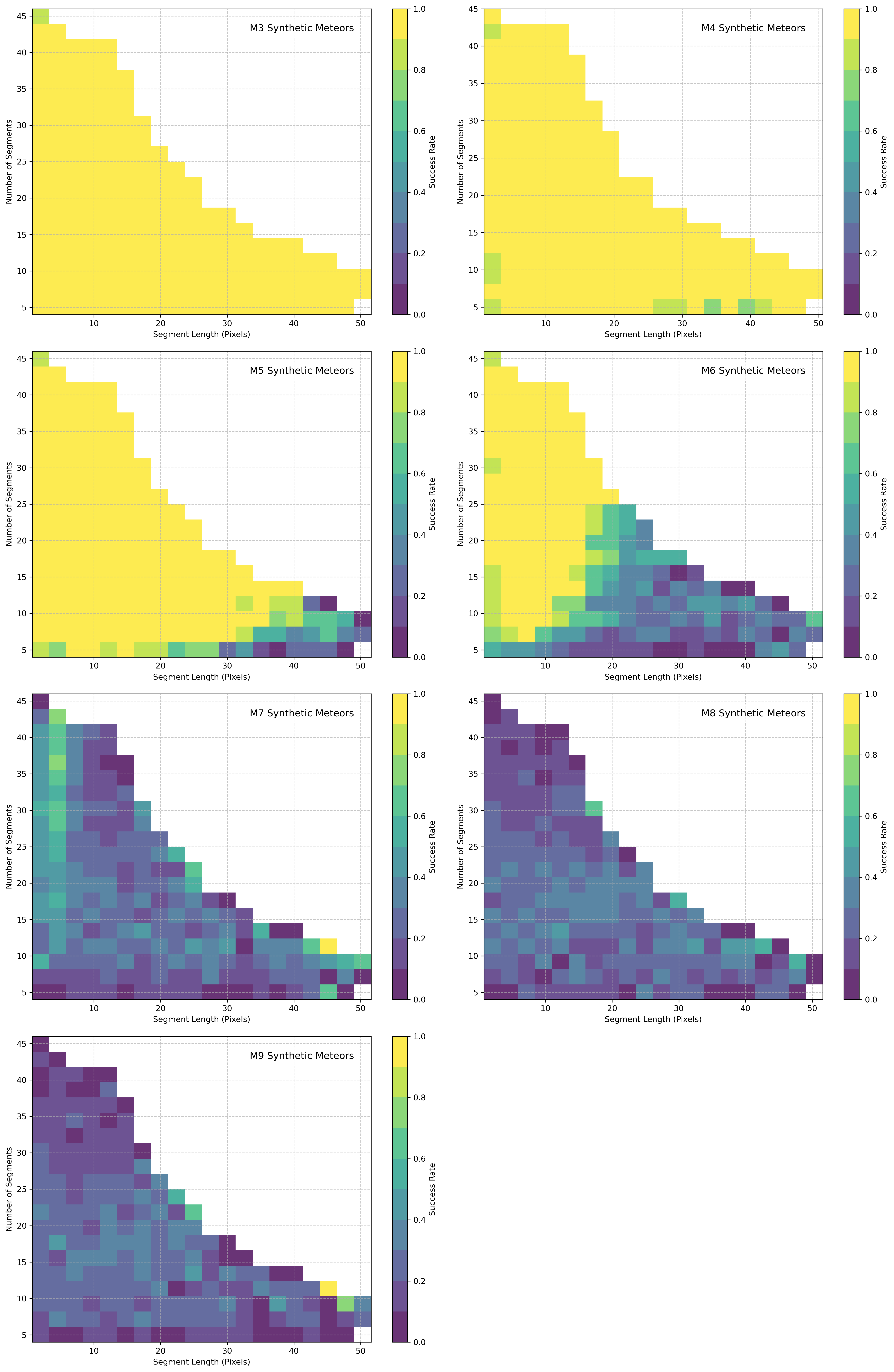}
    \caption{The detection success rate synthetic meteors with different peak magnitudes shows a dependence on the length of the segments. Meteors fainter than about magnitude 5 show an increasing number of missed detections at longer trail lengths.}
    \label{fig:SegmentsVsLength_M3-M9}
\end{figure}

\begin{figure}
    \centering
    \includegraphics[width=0.9\textwidth]{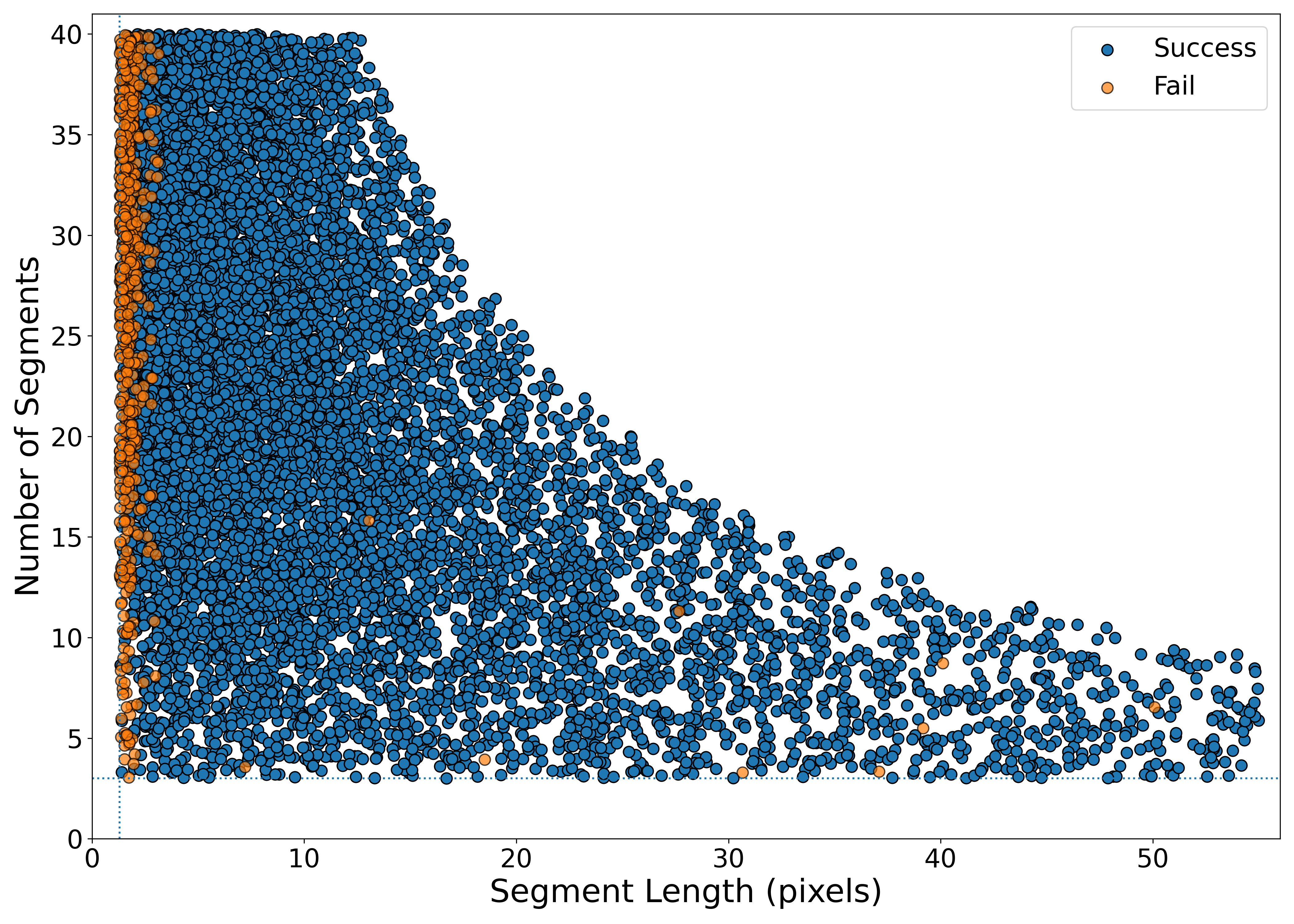}
    \caption{ Number of track segments vs segment length for a random set of 10,000 peak magnitude 5 meteors with a flat light curve shows that most DetApp detection failures occur for very short segment lengths of 1-2 pixels.}
    \label{fig:SegmentLvsTrackSegments-Flat}
\end{figure}

\textbf{Flat light curve diagnostics.} With a trail-length range of 1.3--55 pixels/frame and a maximum track length of 600 pixels (ca.\ 17.5\textdegree), 10,000 flat-light-curve meteors were simulated per peak magnitude from 3--9. Figure \ref{fig:SegmentsVsLength_M3-M9} shows the resulting detection success rate as a function of segment length and peak magnitude, and Figure \ref{fig:SegmentLvsTrackSegments-Flat} shows that failures are concentrated between the 1.3-pixel minimum motion cutoff and about 2 pixels.

\begin{figure}
    \centering
    \includegraphics[width=0.9\textwidth]{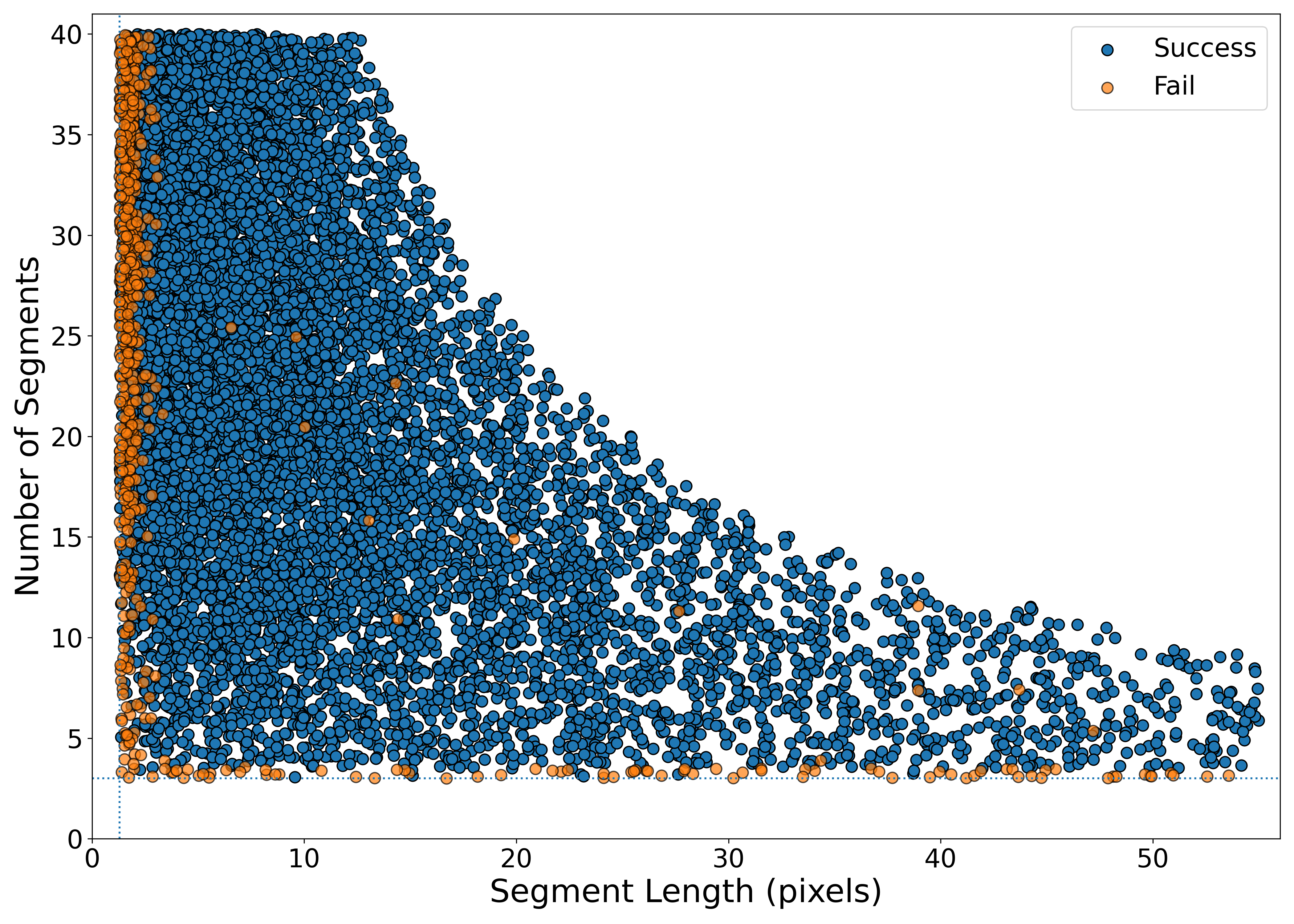}
    \caption{Segment length vs number of track segments for a random set of 10,000 peak magnitude 5 meteors with a beta-function light curve. DetApp failures tend to be confined to short segment lengths (<3 pixels) and trails with only 3 or 4 segments.}
    \label{fig:SegmentLvsTrackSegments-Beta}
\end{figure}

\begin{figure}
    \centering
    \includegraphics[width=0.9\textwidth]{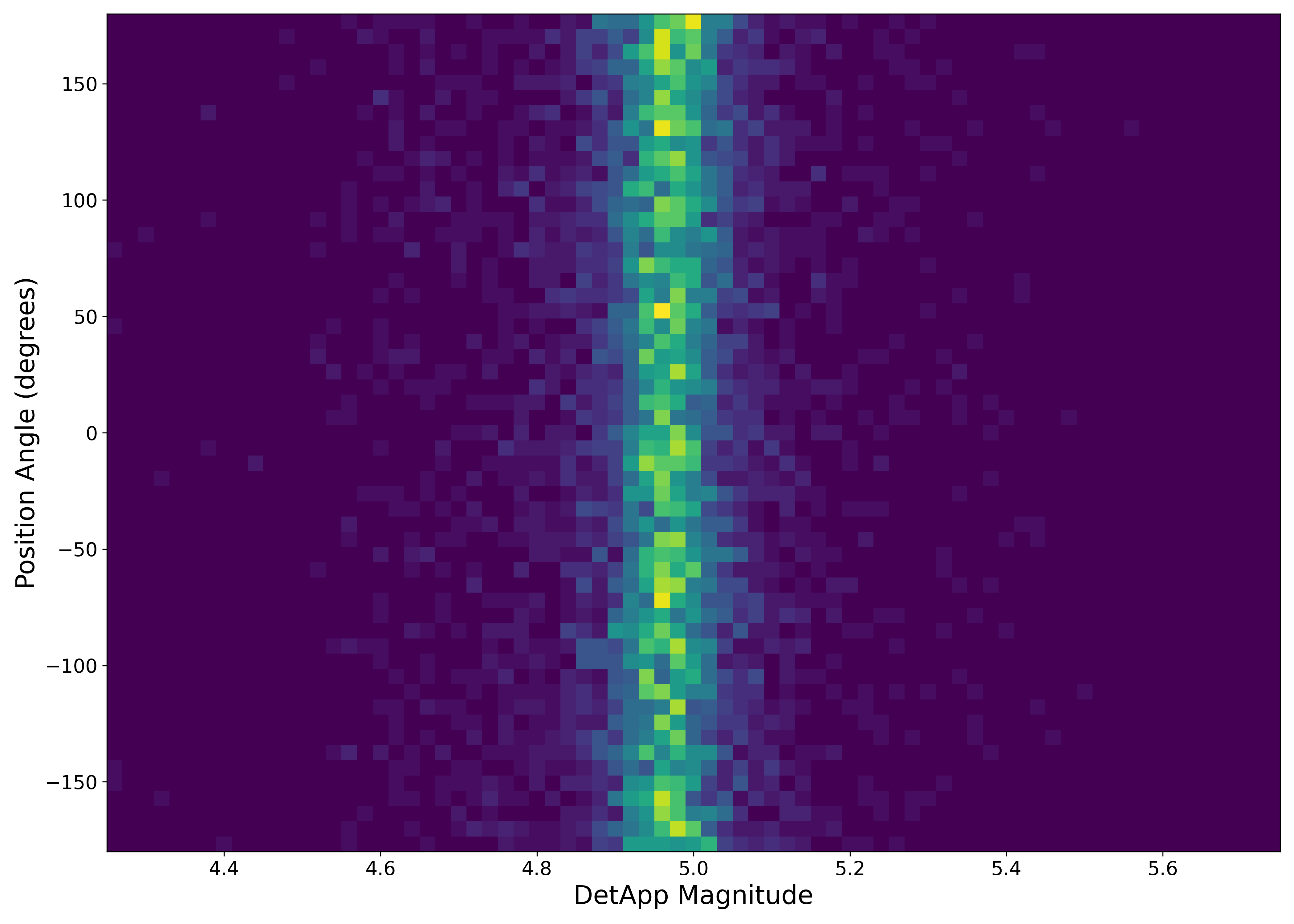}
    \caption{The position angle of the meteor track plotted against the peak detected magnitude shows that the DetApp computed magnitude is not dependent on the position angle of the meteor. }
    \label{fig:PAvsMag-Beta}
\end{figure}

\textbf{Beta-distribution light curves.} The beta function, Euler's integral of the first kind,

\begin{equation}
    B(\alpha,\beta) = \int_{0}^{1} t^{\alpha-1}(1-t)^{\beta-1}dt
\label{eq:beta_function}
\end{equation}

is used as the normalizing constant of the beta distribution,

\begin{equation}
f(x) = \frac{x^{\alpha-1}(1-x)^{\beta-1}}{B(\alpha,\beta)},
\label{eq:beta_distribution}
\end{equation}

with $\alpha,\beta$ shape parameters and $x\in[0,1]$, used to describe the rise and fall of a meteor light curve between its defined minimum and maximum. Shape parameters are estimated from the mean and variance of a training set of observed EMCCD light curves, from which synthetic events are classified as early-, late-, or symmetric-peaking. Figures \ref{fig:SegmentLvsTrackSegments-Beta} and \ref{fig:PAvsMag-Beta} show the resulting segment-length failure distribution and the (absent) dependence of DetApp's computed magnitude on track position angle.

\textbf{Realistic trajectory simulations.} ShowerSim was modified to generate two-station meteors over an arbitrary radiant grid with per-radiant, per-time-of-day velocity bounds computed from the WMPL Orbit code, exiting each grid point after 100 consecutive failures or 100 successes. Processing was distributed across a compute cluster: the radiant-grid generation step used up to 480 cores and took 1--2 days per run, while injecting the resulting trajectories into real imagery and running them through DetectionApp used 48--96 cores and took about 2 days to process the roughly 40,000 synthetic meteors in a single magnitude dataset.

\textbf{Composition modelling.} Using MetSim, we modelled iron-rich, silicate-rich (Draconid-like), and cometary (Perseid-like) light curves by varying density (cometary: 0.1--0.4 g/cm$^3$; silicate-rich: 2--3.5 g/cm$^3$; iron-rich: 5--8 g/cm$^3$), ablation coefficient, and begin height. Draconid and Perseid runs used begin heights of 95~km ($\sigma=3$) and 105~km ($\sigma=3$) and speeds of 20.9~km/s ($\sigma=0.04$) and 59.1~km/s ($\sigma=2.4$), respectively, generating more than a million synthetic meteors across 15 runs.

\end{document}